\documentclass[aps,prapplied,twocolumn,superscriptaddress,floatfix]{revtex4-2}

\usepackage[T1]{fontenc}
\usepackage[utf8]{inputenc}
\usepackage{amsmath,amssymb,graphicx,booktabs,placeins}
\usepackage{url}
\usepackage[colorlinks=true,linkcolor=blue,citecolor=blue,urlcolor=blue]{hyperref}
\makeatletter
\AtBeginDocument{\def\bibsection{\par\begingroup\baselineskip26\p@\bib@device{\columnwidth}{\columnwidth}\endgroup\nobreak\addvspace{10\p@}\par}}
\makeatother

\begin{document}

\title{Computational-subspace sideband reset of a fixed-frequency transmon under realistic control constraints}

\author{Dengfeng Li}
\email{lidengfeng@suat-sz.edu.cn}
\affiliation{Faculty of Computility Microelectronics, Shenzhen University of Advanced Technology, Shenzhen, Guangdong 518107, China}
\affiliation{Guangdong Provincial Key Laboratory of Computility Microelectronics, Shenzhen, Guangdong 518107, China}
\affiliation{Pengxin Quantum Technology (Shenzhen) Co., Ltd., Shenzhen, Guangdong 518107, China}
\author{Jingjing Hu}
\email{hujingjing@suat-sz.edu.cn}
\affiliation{Faculty of Computility Microelectronics, Shenzhen University of Advanced Technology, Shenzhen, Guangdong 518107, China}
\affiliation{Guangdong Provincial Key Laboratory of Computility Microelectronics, Shenzhen, Guangdong 518107, China}
\affiliation{Pengxin Quantum Technology (Shenzhen) Co., Ltd., Shenzhen, Guangdong 518107, China}
\author{Shuoming An}
\email{anshuoming@suat-sz.edu.cn}
\affiliation{Faculty of Computility Microelectronics, Shenzhen University of Advanced Technology, Shenzhen, Guangdong 518107, China}
\affiliation{Guangdong Provincial Key Laboratory of Computility Microelectronics, Shenzhen, Guangdong 518107, China}
\affiliation{Pengxin Quantum Technology (Shenzhen) Co., Ltd., Shenzhen, Guangdong 518107, China}

\date{\today}

\begin{abstract}
Fixed-frequency transmons are constrained by a parity selection rule that forbids coupling within the qubit-cavity single-excitation doublet under weak drives. This work presents a computational-subspace reset protocol leveraging native XY and readout lines: a resonant Rabi pulse dresses the qubit, while a red sideband drive applied to the readout port converts dispersive coupling into an effective exchange. Cavity loss pumps the system toward a dark dressed state. Drawing on open-system shortcuts-to-adiabaticity techniques, we introduce an innovative unwinding sequence that drains the cavity displacement prior to Rabi-pulse turn-off, followed by a phase-locked pulse to map the dark state onto the bare ground state. No extra hardware or calibrated e--f transition pulse is required. Simulations with a full exact transmon model demonstrate that this hardware-agnostic reset achieves computational-subspace cooling within several microseconds and preserves low residual excitation under realistic device noise. It delivers a practical all-microwave reset solution for long-lived transmons equipped with narrow-linewidth readout cavities.
\end{abstract}

\maketitle

\section{Introduction}\label{sec:intro}

Circuit quantum electrodynamics~\cite{blais2004,wallraff2004,blais2021} and the charge-noise insensitivity of the transmon~\cite{koch2007,schreier2008} underpin superconducting quantum processors, whose error rates now reach the surface-code threshold~\cite{barends2014}. Each cycle of control and readout needs a reset before the next one, and passive relaxation over a lifetime $T_1$ of several hundred microseconds is too slow. Fixed-frequency transmons resist flux noise but have no frequency knob to reset with. Their readout cavity, already coupled to the qubit and already leaky, is the natural drain.

Existing all-microwave resets route the excitation to a lossy mode at different costs. Throughout, $|g\rangle$, $|e\rangle$, and $|f\rangle$ denote the ground state and first two excited states of the transmon, and the cavity photon number is written second, as in $|g,0\rangle$. The $\Lambda$ funnel of Magnard et al.~\cite{magnard2018} drives $|e\rangle\to|f\rangle$ while a second tone induces $|f,0\rangle\to|g,1\rangle$, with rate ceiling $\kappa/3$ for cavity linewidth $\kappa$. The pulsed reset of Egger et al.~\cite{egger2018} applies the same transitions sequentially and reaches $1.7\%$ residual in $210\,\mathrm{ns}$ with a calibrated $e$--$f$ pulse. The double-drive reset of Geerlings et al.~\cite{geerlings2013} operates at order $\kappa$ but requires the strong-dispersive regime~\cite{schuster2007}. Others add hardware: flux modulation~\cite{zhou2021}, Purcell filters~\cite{sunada2022}, engineered environments~\cite{kim2025}, giant-atom coupling~\cite{hu2024}, or a tunable coupler between fixed-frequency transmons~\cite{chen2026}. Feedback is limited by the readout chain~\cite{riste2013,reed2010}, and strong readout induces transitions~\cite{sank2016}. Shortcuts~\cite{gueryodelin2019,yin2022,an2016} and engineered dissipation~\cite{verstraete2009,shankar2013} redistribute or stabilize states rather than supply a drain, and bosonic codes reset a cavity mode~\cite{ofek2016,campagne2020}.

The fixed-frequency transmon sharpens the problem. Its one-excitation Jaynes--Cummings doublet~\cite{blais2004,wallraff2004}, $|\tilde e,0\rangle$ and $|\tilde g,1\rangle$, shares one excitation and is closed to a weak transverse linear drive: the drive changes the excitation number by one, so the first-order matrix element between the two doublet states vanishes identically. Strong-drive, multiphoton, and subharmonic processes lie outside this argument and are not used here. The schemes above therefore pass through $|f\rangle$ or dress the qubit to open a first-order exchange inside the computational subspace, the span of $|g,0\rangle$ and $|e,0\rangle$ with the cavity in vacuum.

Our protocol combines two established techniques. Resolved sideband cooling brings trapped ions~\cite{diedrich1989,leibfried2003,leibrandt2009} and mechanical oscillators~\cite{schliesser2008,teufel2011,chan2011,aspelmeyer2014} toward their ground state: a tone detuned by one quantum turns each excitation into a photon that leaves the system. Cavity-assisted bath engineering, with which Murch et al. drove a transmon and used its readout cavity as a bath that prepared a selected dressed state~\cite{murch2012}, supplies the bath. Here a resonant Rabi tone dresses the qubit into $|\pm\rangle=(|g\rangle\pm|e\rangle)/\sqrt2$, and a cavity drive red-detuned from the cavity by the dressed splitting acts as the sideband, so one qubit excitation exchanges resonantly for one cavity photon. Cavity loss carries the photon away and leaves the qubit in its dark dressed state, the lower dressed state with no cavity photon. Karaev et al.~\cite{karaev2025} proposed the exchange to initialize a high-$Q$ cavity mode. Blumenthal et al.~\cite{blumenthal2026} realized it with the transmon as ancilla, switching the Rabi tone off, returning the ancilla to its bare ground state with a $\pi/2$ pulse, and only then ramping off the sideband drives. The open case is the qubit itself as the target, on a device whose only lossy mode is its own readout cavity. The change of target changes the sequence: the exchange and the Stark shift must be removed before the Rabi tone that defines the dark state is switched off, and ramping that tone off first raises the residual of this waveform by two orders of magnitude; see Sec.~\ref{sec:routes}.

Here we propose and analyze that reset as a design framework. A resonant Rabi tone and a red sideband tone, applied through the XY and readout ports, respectively, turn the readout cavity into a reset pump, and a calibrated unwinding sequence completes the reset to the bare ground state $|g,0\rangle$. Both lines are already present, so the protocol needs no additional control line, tunable element, dissipator, or auxiliary mode, and no calibrated pulse on the leakage transition. The framework maps the device spectrum, qubit-cavity coupling, dissipation rates, initial state, and control constraints onto the reachable residual error, total duration, and operating window. The optimized pulse is one instance; the analytic estimates state which conclusions transfer to other devices and which remain specific to the reference point. The contributions are the qubit-targeted sequence with its drain-first unwinding, the rate and residual estimates, the optimization in the full-coupling qubit-cavity Hamiltonian, and the calibration procedure.

Starting from the full transmon Hamiltonian, we derive the effective exchange, its rate, and the leading residual estimates: the dark-state estimate $(G/2\Omega_R)^2$ with exchange $G$ and Rabi frequency $\Omega_R$; the Purcell floor $(g/\Delta)^2/2$ of the unfiltered readout port, present only in the full-coupling model; and the material estimate $1/(\kappa T_2)$ with qubit coherence time $T_2$. We also derive the AC-Stark condition $\Delta_q=-2\chi|\bar\alpha|^2$ for the Rabi-tone detuning $\Delta_q$ and the port envelope that realizes a prescribed displacement.

In the full-coupling Hamiltonian an optimized waveform resets the computational subspace in $6.04\,\mu\mathrm{s}$, including ringdown, at $\kappa/(2\pi)=0.25\,\mathrm{MHz}$. The model keeps the exact transmon energies and charge matrix elements, coupled by the full charge-cavity exchange to the readout mode. The worse basis seed $|g,0\rangle$ or $|e,0\rangle$ leaves $P_e=4.97\times10^{-4}$ and $P_f=1.9\times10^{-6}$, and the worst case over the computational subspace leaves $P_e=5.46\times10^{-4}$ and joint ground-state fidelity $0.9984$. At the working point, $T_1=300\,\mu\mathrm{s}$, $T_\varphi=1\,\mathrm{ms}$, and thermal occupancy $10^{-3}$, the worst case rises to $P_e=3.27\times10^{-3}$ and fidelity $0.9947$. Table~\ref{tab:realism} in Appendix~\ref{app:C} collects the ideal and working-point values. The quoted duration excludes the cavity pre-drain and the removal of pre-existing leakage.

Sec.~\ref{sec:model} gives the full-coupling model and the mechanism; Sec.~\ref{sec:routes} the exchange, residual estimates, unwinding, and waveforms; Sec.~\ref{sec:boundary} the relation to existing work; Sec.~\ref{sec:rules} the design rules, calibration, and decoherence budget; and Sec.~\ref{sec:conclusion} concludes. Appendices~\ref{app:A}--\ref{app:E} give the analytic derivation, the model variants and numerical checks, the numerical methods and assertions, the hardware comparison, and the effective rate theory with its bounds.

\section{Model and mechanism}\label{sec:model}

We state the full-coupling model used for all headline numbers and the mechanism that opens the closed doublet. Table~\ref{tab:notation} collects the notation, Appendix~\ref{app:A} derives the analytic dispersive description, and Appendix~\ref{app:B} compares the model variants used for checks. The mechanism builds on the cavity-assisted bath engineering of Murch et al.~\cite{murch2012} and on the Rabi-dressed sideband exchange proposed in Ref.~\cite{karaev2025} and realized in Ref.~\cite{blumenthal2026}. Here we state it in the form needed for the reset and then optimize its performance.

\subsection{Starting point: circuit and full-coupling-model Hamiltonian}\label{sec:box}

\begin{figure*}[!t]
\setlength{\abovecaptionskip}{4pt}
\includegraphics[width=\textwidth]{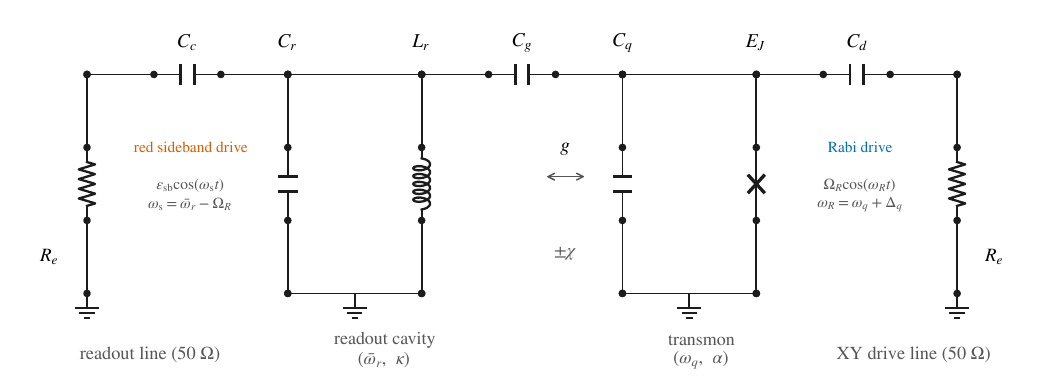}
\caption{Circuit and drive scheme. A readout line of port resistance $R_e$ couples through $C_c$ to the readout cavity, a parallel $LC$ circuit of frequency $\omega_r$ and loss rate $\kappa$. The cavity couples through $C_g$ to the transmon, and an XY line couples to the transmon island through $C_d$. The red sideband tone at $\omega_{\rm s}=\bar\omega_r-\Omega_R$ enters through the readout port, and the Rabi tone at $\omega_R=\omega_q+\Delta_q$ through the XY port. Relative to the mean dressed cavity frequency $\bar\omega_r$, the cavity shift is $+\chi$ with the qubit in $|g\rangle$ and $-\chi$ with it in $|e\rangle$. Table~\ref{tab:box} lists the parameters.}
\label{fig:circuit}
\end{figure*}

The device is a fixed-frequency transmon coupled through a coupling capacitance $C_g$ to a readout cavity, which is coupled through $C_c$ to a readout line, Fig.~\ref{fig:circuit}. In the laboratory frame, the undriven Hamiltonian of the full-coupling model, which keeps the full multi-level charge--cavity coupling, is
\begin{equation}
\frac{H_{\rm lab}}{\hbar}=\frac{H_q}{\hbar}+\omega_{r,\rm bare}a^\dagger a+g\,(a+a^\dagger)\frac{\hat n}{n_{01}},
\label{eq:Hlab}
\end{equation}
where $a$ annihilates a cavity photon and $H_q=4E_C(\hat n-n_g)^2-E_J\cos\hat\varphi$ is the transmon, with charging energy $E_C$, Josephson energy $E_J$, dimensionless Cooper-pair number operator $\hat n$, offset charge $n_g$, and phase $\hat\varphi$. We normalize the charge operator by $n_{01}=\langle g|\hat n|e\rangle$, real and positive by the phase choice of $|g\rangle$ and $|e\rangle$, so $g$ is the vacuum Rabi coupling of the $g$--$e$ transition and the coupling to any other transition $j\leftrightarrow k$ is $g\,n_{jk}/n_{01}$ with $n_{jk}=\langle j|\hat n|k\rangle/n_{01}$. The exact charge matrix elements beyond the $g$--$e$ transition are not set to their harmonic-ladder values~\cite{koch2007,blais2004,blais2021}. We diagonalize $H_q$ at the charge sweet spot $n_g=0$, where the transition frequency is stationary in the offset charge, with $\hat n$ running from $-20$ to $20$. This gives the five transmon eigenstates $|j\rangle$ with energies $\hbar\omega_j$ counted from the ground state and the exact charge matrix elements; Appendix~\ref{app:B} shows that this cutoff is converged.

Its qubit frequency is fixed at fabrication. For the reference device, the transmon transition is $\omega_q/(2\pi)=5\,\mathrm{GHz}$, the $g$--$e$ transition of the coupled system, which the coupling lowers by $0.8\,\mathrm{MHz}$ from the bare value. With $\omega_{jk}=\omega_k-\omega_j$ denoting the transition frequency between levels $j$ and $k$, the anharmonicity $\alpha=\omega_{12}-\omega_{01}$ is $\alpha/(2\pi)=-240\,\mathrm{MHz}$. We use $E_C/h=215.2\,\mathrm{MHz}$ and $E_J/h=15.86\,\mathrm{GHz}$ in the charge-basis diagonalization. The charge matrix elements in units of $n_{01}$ are $1.379$ between $|e\rangle$ and $|f\rangle$ and $-1.641$ between $|f\rangle$ and the third excited state, where a harmonic ladder would give $\sqrt2$ and $-\sqrt3$. The cavity frequency measured with the qubit in $|g\rangle$ is $\omega_r/(2\pi)=7.000\,\mathrm{GHz}$ with linewidth $\kappa/(2\pi)=0.25\,\mathrm{MHz}$, so $\Delta/(2\pi)=-2.0\,\mathrm{GHz}$ with $\Delta=\omega_q-\omega_r$, and the cavity pull between $|g\rangle$ and $|e\rangle$ is $2\chi/(2\pi)=0.25\,\mathrm{MHz}$, so $\chi/(2\pi)=0.125\,\mathrm{MHz}$. Rates such as $\kappa$ and $\chi$ are angular rates; their values and the drive budgets are quoted in MHz as the rate divided by $2\pi$. The critical photon number $n_{\rm crit}=\Delta^2/(4g^2)$ marks where the dispersive description breaks down. Three cavity frequencies are distinguished throughout: the bare $\omega_{r,\rm bare}/(2\pi)=6.9992\,\mathrm{GHz}$, the frequency measured in $|g\rangle$, $\omega_r/(2\pi)=7.000\,\mathrm{GHz}$, raised above the bare value by $g^2/(2\pi|\Delta|)\simeq0.83\,\mathrm{MHz}$, and the mean of the $|g\rangle$ and $|e\rangle$ frequencies, $\bar\omega_r/(2\pi)=6.9999\,\mathrm{GHz}$, which references the port envelope defined below. Table~\ref{tab:box} collects the parameters, and the Lamb shifts of the transmon levels are absorbed in $\omega_q$.

Two tones drive the circuit, Fig.~\ref{fig:circuit}. A Rabi tone at $\omega_R=\omega_q+\Delta_q(t)$ drives $\hat n/n_{01}$ through the XY line. A red sideband tone at $\omega_{\rm s}$ enters through the readout port, detuned below $\bar\omega_r$ by $\delta_{\rm sb}=\bar\omega_r-\omega_{\rm s}$; on resonance, $\delta_{\rm sb}=\Omega_R$. Here and below, $\Omega_R$ without an argument denotes this fixed on-resonance Rabi frequency, whereas the time-dependent envelope is written $\Omega_R(t)$. The sideband drive is described by the slow envelope
\begin{equation}
\varepsilon(t)=-\Big(\delta_{\rm sb}+\frac{i\kappa}{2}\Big)\bar\alpha(t)-i\dot{\bar\alpha}(t),
\label{eq:port}
\end{equation}
where $\bar\alpha(t)$ is the prescribed real displacement referred to $\bar\omega_r$. The derivative term is the counterdiabatic term of shortcuts to adiabaticity for a displaced harmonic oscillator~\cite{an2016}: with it the cavity follows $\bar\alpha(t)$ exactly and the fluctuation mode is not excited, however fast the ramps, and it carries over to a lossy mode where Eq.~\eqref{eq:port} is still exact~\cite{yin2022}. It is also the cavity counterpart of a DRAG quadrature~\cite{motzoi2009}. On the plateau, Eq.~\eqref{eq:port} gives $\varepsilon=-(\delta_{\rm sb}+i\kappa/2)\bar\alpha$, whose magnitude is $\delta_{\rm sb}|\bar\alpha|$ to within $\kappa^2/(4\delta_{\rm sb}^2)$. The tone at the port has twice this amplitude, $\varepsilon_{\rm sb}=2|\varepsilon|$, because $\varepsilon(t)e^{-i\omega_{\rm s}t}a+\mathrm{c.c.}$ is the envelope form of $\varepsilon_{\rm sb}\cos(\omega_{\rm s}t)(a+a^\dagger)$; on resonance $\varepsilon_{\rm sb}=2\Omega_R|\bar\alpha|$, the quantity compared with the drive budget, capped at $40\,\mathrm{MHz}$ in this convention. The realized mean cavity amplitude is written $\alpha_{\rm eff}=\langle a\rangle$ below. The full-coupling driven Hamiltonian in the laboratory frame is
\begin{equation}
\begin{aligned}
\frac{H(t)}{\hbar}={}&\frac{H_{\rm lab}}{\hbar}+\varepsilon(t)e^{-i\omega_{\rm s} t}a+\varepsilon^*(t)e^{i\omega_{\rm s} t}a^\dagger\\
&+\Omega_x(t)\cos[\omega_qt+\psi(t)]\,\frac{\hat n}{n_{01}}\\
&+\Omega_y(t)\sin[\omega_qt+\psi(t)]\,\frac{\hat n}{n_{01}},
\end{aligned}
\label{eq:Hdrive}
\end{equation}
where $\psi(t)=\int\Delta_q(t')\,dt'$ is the accumulated phase with the Rabi-tone detuning $\Delta_q(t)=-2\chi|\bar\alpha(t)|^2$ fixed by the AC-Stark condition of Sec.~\ref{sec:selection}; $\Omega_x$ and $\Omega_y$ are the in-phase and quadrature envelopes, with the Rabi convention $P_e(t)=\sin^2(\Omega_Rt/2)$ for a resonant drive. In the frames rotating at $\omega_q$ and $\omega_{\rm s}$, the full-coupling model keeps the terms of Eq.~\eqref{eq:Hdrive} rotating at the qubit-cavity detuning and drops the sum-frequency terms at $\omega_q+\omega_{\rm s}$, $2\omega_q$, and $2\omega_{\rm s}$; the all-terms model keeps every term. The name full-coupling model denotes a five-level charge-basis transmon coupled by the full multilevel charge-cavity exchange to one truncated readout mode. It is exact in the transmon, its levels, energies, and charge matrix elements, and in the charge-cavity exchange within this rotating-frame approximation, but not a complete description of every physical coupling of the device.

Unless stated otherwise, the reset numbers in this paper are computed in the full-coupling model of Eq.~\eqref{eq:Hlab}, with the Rabi tone driving $\hat n/n_{01}$ and the sideband entering the cavity with Eq.~\eqref{eq:port}. The coupling is fixed by matching the exact cavity pull $2\chi=\kappa$: $g/(2\pi)=40.78\,\mathrm{MHz}$ with the sum-frequency terms dropped and $41.45\,\mathrm{MHz}$ with them kept in the all-terms model. The closed-form value $g/(2\pi)=48.30\,\mathrm{MHz}$ is not used for these numbers; it enters only the dispersive model, in Appendix~\ref{app:A} and the protocol comparison of Appendix~\ref{sec:compare}.

\subsection{Selection rule and Rabi-dressed exchange}\label{sec:selection}

The selection rule follows from parity. In the exact transmon eigenbasis at the charge sweet spot $n_g=0$, define $n_{jk}=\langle j|\hat n|k\rangle/n_{01}$. The diagonal elements vanish; $n_{ge}=1$ by normalization, $n_{ef}=1.379$, and $n_{fh}=-1.641$, where $|h\rangle$ is the third excited state. With $\Pi_q|j\rangle=(-1)^j|j\rangle$ and $\Pi_c=(-1)^{a^\dagger a}$, the total parity $\Pi=\Pi_q\Pi_c$ commutes with $H_{\rm lab}$, while both drive operators are odd:
\begin{equation}
\Pi\,\frac{\hat n}{n_{01}}\,\Pi^{-1}=-\frac{\hat n}{n_{01}},\qquad
\Pi\,(a+a^\dagger)\,\Pi^{-1}=-(a+a^\dagger).
\label{eq:parity}
\end{equation}
The two undriven one-excitation eigenstates $|\tilde e,0\rangle$ and $|\tilde g,1\rangle$ both have odd parity, whereas each drive operator maps the one-excitation subspace onto the opposite-parity sector:
\begin{equation}
\langle\tilde e,0|\frac{\hat n}{n_{01}}|\tilde g,1\rangle
=\langle\tilde e,0|(a+a^\dagger)|\tilde g,1\rangle=0,
\label{eq:selection}
\end{equation}
so the first-order, single-photon matrix element of a weak transverse linear drive at the doublet gap vanishes. In the full-coupling model it is below $10^{-15}$: a symmetry selection rule, not a near-resonance accident. The argument covers every transverse drive at the charge sweet spot and the first-order matrix element, not multiphoton or strongly driven transitions. A longitudinal flux modulation of a tunable qubit is parity-even and does open the doublet, as used in parametric reset~\cite{zhou2021}.

First, start from the original driven Hamiltonian $H(t)$ of Eq.~\eqref{eq:Hdrive}. One cavity photon shifts every transmon level, the origin of the dispersive coupling: the interaction $g(a+a^\dagger)\hat n/n_{01}$ moves $|j\rangle$ between opposite-parity levels while creating or absorbing a photon, and second-order perturbation in $g$ over the retained levels gives the pull of level $j$,
\begin{equation}
s_j=g^2\sum_{k\ne j}n_{jk}^2\left[\frac{1}{\bar\omega_r-(\omega_k-\omega_j)}
-\frac{1}{\bar\omega_r+(\omega_k-\omega_j)}\right].
\label{eq:pull}
\end{equation}
The two bracketed terms are the virtual paths. By parity, only adjacent levels and levels three steps away couple to level $j$; levels above $|f\rangle$ enter through the latter matrix elements, changing the computational pull by $0.4\%$, while the $e$--$f$ term alone is $4.7$ times the pull. At the coupling of Table~\ref{tab:box}, the sum gives $2\chi/(2\pi)=243\,\mathrm{kHz}$, within $3\%$ of the exact $250\,\mathrm{kHz}$; most of this difference is the sum-frequency virtual paths retained in Eq.~\eqref{eq:pull} but dropped in the full-coupling model, while higher-order corrections to $s_j$ are of relative order $(g/\Delta)^2$. The second-order value would lower $G$ by $3\%$ and the dark-state estimate by $6\%$; all results use the exact pull. These shifts define $S=\sum_j s_j|j\rangle\langle j|$; the dispersive Hamiltonian after this step is
\begin{equation}
\frac{H_1}{\hbar}=\sum_j\tilde\omega_j|j\rangle\langle j|+\bar\omega_r a^\dagger a+S a^\dagger a,
\label{eq:H1}
\end{equation}
with $\tilde\omega_j$ the Lamb-shifted level frequencies.

Second, transform $H(t)$ by rotating to the two-tone frames, dressing the qubit with a resonant Rabi tone, and displacing the cavity, $a=\bar\alpha(t)+\delta a$, with real $\bar\alpha(t)$ fixed by Eq.~\eqref{eq:port} to cancel the linear fluctuation terms of Eq.~\eqref{eq:Hdrive}, leaving the fluctuation mode coupled only through $S$. In the $g$--$e$ block with $n_{ge}=1$, the drive of Eq.~\eqref{eq:Hdrive} after dropping its counter-rotating component is
\begin{equation}
\frac{H_R}{\hbar}=\frac{\Omega_R(t)}{2}\,\frac{\hat n}{n_{01}}
\;\longrightarrow\;
\frac{\Omega_R(t)}{2}\,\sigma_x
=\frac{\Omega_R(t)}{2}\,\tau_z,
\label{eq:rabiblock}
\end{equation}
with $\sigma_x=|g\rangle\langle e|+|e\rangle\langle g|$, $\sigma_z=|e\rangle\langle e|-|g\rangle\langle g|$, and the dressed states
\begin{equation}
\begin{aligned}
|\pm\rangle&=\frac{|g\rangle\pm|e\rangle}{\sqrt2},\\
\tau_z&=|+\rangle\langle+|-|-\rangle\langle-|,\\
\tau_\pm&=|\pm\rangle\langle\mp|.
\end{aligned}
\label{eq:dressedstates}
\end{equation}
The last equality of Eq.~\eqref{eq:rabiblock} writes the same operator in the dressed basis, with inverse rotation $|g\rangle=(|+\rangle+|-\rangle)/\sqrt2$, $|e\rangle=(|+\rangle-|-\rangle)/\sqrt2$ and bare-operator map $\sigma_x\mapsto\tau_z$, $\sigma_z\mapsto-(\tau_++\tau_-)$: the Rabi drive is diagonal and the dispersive coupling transverse. We use $\tau_z$ henceforth. The drive also mixes $|f\rangle$ through $n_{ef}=1.379$, with leading admixture probability $(\Omega_R n_{ef}/(2\sqrt2\alpha))^2=3.3\times10^{-4}$ against the harmonic-ladder estimate $\Omega_R^2/(4\alpha^2)=3.5\times10^{-4}$, retained in the full-coupling propagation. Within the $g$--$e$ block, only the relative shift of $|g\rangle$ and $|e\rangle$ is dynamical; with $s_g=s_0$, $s_e=s_1$, $\chi=(s_g-s_e)/2$, $S=\frac{s_g+s_e}{2}\mathbf 1-\chi\sigma_z$ becomes
\begin{equation}
S=\frac{s_g+s_e}{2}\,\mathbf 1+\chi(\tau_++\tau_-).
\label{eq:Sdressed}
\end{equation}
The rotating frame gives the cavity term $\delta_{\rm sb}\delta a^\dagger\delta a$ and dressed detuning $\Delta_q(\tau_++\tau_-)/2$; the identity part of $S$ is absorbed into the mean-pull drive of Appendix~\ref{app:B}. Since $\bar\alpha$ is real, $a^\dagger=\bar\alpha+\delta a^\dagger$, and the dressed displaced Hamiltonian is
\begin{equation}
\begin{aligned}
\frac{H_2}{\hbar}={}&\frac{\Omega_R(t)}{2}\tau_z
+\frac{\Delta_q(t)}{2}(\tau_++\tau_-)
+\delta_{\rm sb}\,\delta a^\dagger\delta a\\
&+\chi(\tau_++\tau_-)\Big(|\bar\alpha|^2+\bar\alpha(\delta a+\delta a^\dagger)\Big)\\
&+\chi(\tau_++\tau_-)\delta a^\dagger\delta a.
\end{aligned}
\label{eq:H2}
\end{equation}

Third, collect the terms of Eq.~\eqref{eq:H2} and keep the resonant part. The detuning and c-number terms combine to $(\Delta_q/2+\chi|\bar\alpha|^2)(\tau_++\tau_-)$ and cancel under the AC-Stark condition
\begin{equation}
\Delta_q(t)=-2\chi|\bar\alpha(t)|^2,
\label{eq:staticcancel}
\end{equation}
which tracks the displacement during the pulse. The photon-number term $\chi(\tau_++\tau_-)\delta a^\dagger\delta a$ rotates at $\Omega_R$ and is dropped. The linear term, multiplied out and grouped by $\tau_\pm$, is
\begin{equation}
\begin{split}
\chi\bar\alpha(\tau_++\tau_-)(\delta a+\delta a^\dagger)
={}&\chi\bar\alpha\left(\tau_+\delta a+\tau_+\delta a^\dagger\right)\\
&+\chi\bar\alpha\left(\tau_-\delta a+\tau_-\delta a^\dagger\right)\\
={}&\chi\bar\alpha\left(\tau_-\delta a^\dagger+\tau_+\delta a\right)\\
&+\chi\bar\alpha\left(\tau_+\delta a^\dagger+\tau_-\delta a\right).
\end{split}
\label{eq:linearpair}
\end{equation}
Labeling states by $|\pm\rangle$ and photon number $|n\rangle$, the pair $\tau_-\delta a^\dagger$ and $\tau_+\delta a$ connects $|+,0\rangle$ and $|-,1\rangle$, whose energy difference $\delta_{\rm sb}-\Omega_R$ vanishes at $\delta_{\rm sb}=\Omega_R$: lowering the dressed qubit releases $\Omega_R$, adding one fluctuation photon costs $\delta_{\rm sb}$. It is stationary in the interaction picture of $H_R$ and the free cavity, the secular part of Eq.~\eqref{eq:linearpair}. The other pair connects $|-,0\rangle$ and $|+,1\rangle$, is detuned by $2\Omega_R$, and is dropped in the rotating-wave approximation; its residual admixture is quantified in Appendix~\ref{app:A}. Keeping only the stationary pair gives the exchange Hamiltonian $H_3$
\begin{equation}
\frac{H_3}{\hbar}=G\left(\tau_+\delta a+\tau_-\delta a^\dagger\right),
\qquad G=\chi|\bar\alpha|,
\label{eq:exchange}
\end{equation}
a Jaynes--Cummings coupling of strength $G=\chi|\bar\alpha|$ between the dressed qubit and the fluctuation mode. It acts on the dressed pair $\{|+,0\rangle,|-,1\rangle\}$ with dark state $|-,0\rangle$, annihilated by both terms; the red sideband pumps the bright component into $|-,1\rangle$ and out through the cavity, while a blue sideband reverses the pairing and heats the qubit. Equations~\eqref{eq:pull}--\eqref{eq:exchange} are evaluated with the exact charge matrix elements and transition energies; the final numbers come from propagating the full-coupling Hamiltonian of Eq.~\eqref{eq:Hdrive}.

The dark dressed state is then unwound to $|g,0\rangle$ in three steps: drain the cavity displacement, ramp off the Rabi tone, and apply a $\pi/2$ pulse phase-locked to the Rabi tone. In the full-coupling model the dressed basis of Eq.~\eqref{eq:dressedstates} is applied to the exact transmon eigenstates $|g\rangle$ and $|e\rangle$, and the dressed-basis populations used in Fig.~\ref{fig:dynamics} are evaluated from the full-coupling density matrix in this basis. The full-coupling model gives all reset numbers; the dispersive description in Appendix~\ref{app:A} explains the mechanism.

\begin{figure*}[!t]
\includegraphics[width=\textwidth]{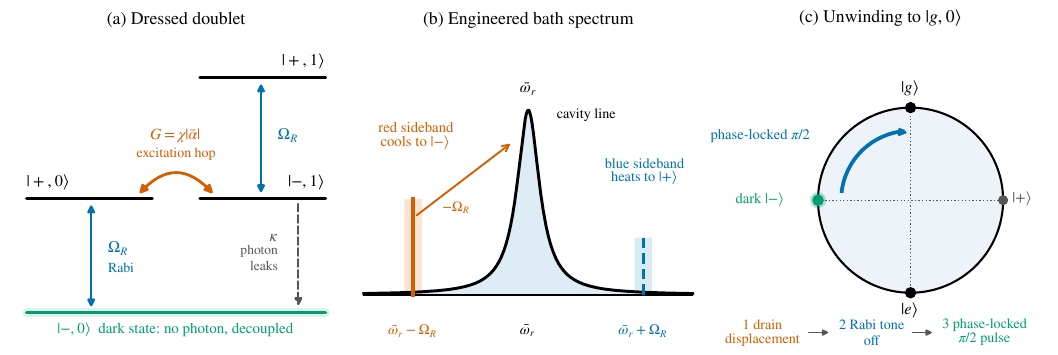}
\caption{Principle of the Rabi-driven cavity-sideband reset. (a) Rabi-dressed pair. The driven pair is $\{|+,0\rangle,|-,1\rangle\}$. The Rabi tone splits each qubit manifold by $\Omega_R$, with dressed states $|\pm\rangle=(|g\rangle\pm|e\rangle)/\sqrt2$. The red sideband tone at $\bar\omega_r-\Omega_R$ makes $|+,0\rangle$ and $|-,1\rangle$ degenerate and opens a first-order exchange $G=\chi|\bar\alpha|$, with dispersive shift $\chi$ and cavity displacement amplitude $\bar\alpha$. Cavity loss $\kappa$ pumps the doublet population into the dark state $|-,0\rangle$. (b) Engineered bath spectrum. The cavity line at $\bar\omega_r$ selects the red-sideband drive at $\bar\omega_r-\Omega_R$, which cools the dressed qubit, whereas the blue sideband at $\bar\omega_r+\Omega_R$ would heat it. (c) Unwinding to the bare ground state. In three steps, drain the sideband displacement, ramp off the Rabi tone, and apply a phase-locked $\pi/2$ pulse to map $|-,0\rangle$ onto $|g,0\rangle$.}
\label{fig:principle}
\end{figure*}

\begin{table}[!htbp]
\caption{Reference device and derived quantities, evaluated in the full-coupling model. Frequencies are $f=\omega/(2\pi)$ except the energy rows $E_C/h$ and $E_J/h$. Here $f_q$ is the transmon transition, $f_r$ the cavity frequency measured with the qubit in $|g\rangle$, $\Delta$ their detuning, and $\alpha$ the anharmonicity. The symbol $g$ is the coupling of the $g$--$e$ transition to the cavity, $\kappa$ the cavity linewidth, and $\chi$ the dispersive shift. The dispersive description breaks down at the critical photon number $n_{\rm crit}$. The relaxation time of the qubit through the unfiltered readout port, which the full-coupling model contains, is $T_1^{\rm Purcell}$. The gap of the one-excitation doublet is $\omega_{\rm D}$, and its excess over the nominal detuning $\Delta_0=|\Delta|$ is $(\omega_{\rm D}-\Delta_0)/(2\pi)$. The decoherence budget uses $T_1=300\,\mu\mathrm{s}$ and $T_\varphi=1\,\mathrm{ms}$.}
\label{tab:box}
\begin{tabular}{@{}lr@{}}
\toprule
Quantity & Value \\
\midrule
$f_q=\omega_q/(2\pi)$ & $5.0\,\mathrm{GHz}$ \\
$f_r=\omega_r/(2\pi)$ & $7.000\,\mathrm{GHz}$ \\
$\Delta/(2\pi)=f_q-f_r$ & $-2.0\,\mathrm{GHz}$ \\
$\alpha/(2\pi)$ & $-240\,\mathrm{MHz}$ \\
$E_C/h$, $E_J/h$ & $215.2\,\mathrm{MHz}$, $15.86\,\mathrm{GHz}$ \\
$g/(2\pi)$ & $40.78\,\mathrm{MHz}$ \\
$\kappa/(2\pi)$ & $0.25\,\mathrm{MHz}$ \\
$\chi/(2\pi)$ & $0.125\,\mathrm{MHz}$ \\
$n_{\rm crit}$ & $601$ \\
$T_1^{\rm Purcell}$ & $1.53\,\mathrm{ms}$ \\
$\omega_{\rm D}/(2\pi)$ & $2.0008\,\mathrm{GHz}$ \\
Doublet gap excess $(\omega_{\rm D}-\Delta_0)/(2\pi)$ & $0.831\,\mathrm{MHz}$ \\
\bottomrule
\end{tabular}
\par\vspace{3pt}
\parbox{\columnwidth}{\footnotesize \textit{Note:} The coupling $g/(2\pi)=40.78\,\mathrm{MHz}$ is obtained by matching the cavity dispersive pull $2\chi/(2\pi)=0.25\,\mathrm{MHz}$ in the full-coupling model. The closed-form Jaynes--Cummings value in Appendix~\ref{app:A}, which assumes a harmonic charge ladder, is $48.30\,\mathrm{MHz}$ and gives $n_{\rm crit}=428.7$ and $T_1^{\rm Purcell}=1.09\,\mathrm{ms}$; it is not used for the full-coupling reset results and enters only the dispersive model, in Appendix~\ref{app:A} and the protocol comparison of Appendix~\ref{sec:compare}. The all-terms model solves the same pull with $g/(2\pi)=41.45\,\mathrm{MHz}$.}
\end{table}

\begin{table}[!htbp]
\caption{Notation of the tones, the displaced cavity field, and the reported quantities. The device parameters are listed in Table~\ref{tab:box}.}
\label{tab:notation}
\small
\setlength{\tabcolsep}{4pt}
\footnotesize
\setlength{\tabcolsep}{3pt}
\begin{tabular}{@{}lp{4.9cm}@{}}
\toprule
Symbol & Meaning \\
\midrule
$\omega_R$, $\omega_{\rm s}$ & frequencies of the Rabi tone and of the sideband tone \\
$\Omega_R$, $\Omega_R(t)$ & Rabi frequency, $P_e(t)=\sin^2(\Omega_Rt/2)$; Rabi envelope \\
$\Delta_q(t)$ & detuning of the Rabi tone from the dressed $g$--$e$ transition \\
$\delta_{\rm sb}=\bar\omega_r-\omega_{\rm s}$ & sideband detuning, equal to $\Omega_R$ on resonance \\
$\varepsilon(t)$, $\varepsilon_{\rm sb}$ & port envelope of the sideband tone; its amplitude on the plateau \\
$a$, $\bar\alpha(t)$, $\delta a$ & cavity annihilation operator; prescribed real displacement, with $a=\bar\alpha+\delta a$; fluctuation mode \\
$\alpha_{\rm eff}=\langle a\rangle$ & realized mean cavity amplitude \\
$G=\chi|\bar\alpha|$ & exchange strength of the dressed pair \\
$|\pm\rangle$, $\tau_z$, $\tau_\pm$ & dressed qubit states and their Pauli operators \\
$|\pm x\rangle$, $|\pm y\rangle$ & cardinal computational superpositions of $|g,0\rangle$ and $|e,0\rangle$ \\
$P_e$, $P_f$ & populations of the first and second excited transmon levels \\
$P_{\rm exc}$ & total qubit excitation, $1-\langle g|\rho_q|g\rangle$ \\
$n_{\rm cav}$ & cavity residual, the mean photon number after ringdown \\
$F_{g,0}$ & joint ground-state fidelity $\langle g,0|\rho|g,0\rangle$ \\
\bottomrule
\end{tabular}
\end{table}

\section{Rabi-driven cavity-sideband reset}\label{sec:routes}

The closed doublet opens once the qubit is dressed by a resonant Rabi tone and the cavity is driven on the red sideband. This section states the exchange and its rate, the conditions and residual estimates, the unwinding, and the optimized waveform.

\subsection{Exchange, dark state, and rate}\label{sec:rdr}

Eq.~\eqref{eq:exchange} describes the exchange on the Rabi-dressed pair $\{|+,0\rangle,|-,1\rangle\}$ with strength $G=\chi|\bar\alpha|$, where $\chi$ is the cavity pull of the transmon, exact in the full-coupling model and given to second order by Eqs.~\eqref{eq:pull}--\eqref{eq:Sdressed}. Fig.~\ref{fig:principle} shows the mechanism. The time-averaged exchange has one dark state within the driven pair, $|-,0\rangle$, annihilated by both exchange terms:
\begin{equation}
\tau_+\delta a\,|-,0\rangle=0,\qquad
\tau_-\delta a^\dagger\,|-,0\rangle=0.
\label{eq:darkstate}
\end{equation}
The first term needs a cavity photon to absorb, and the second would lower a state that is already the lower one. A red sideband keeps precisely the pair that maps $|+,0\rangle$ to $|-,1\rangle$, so the excitation flows from $|+,0\rangle$ into $|-,1\rangle$ and leaves through the cavity. A blue sideband keeps the opposite pairing, making $|+,0\rangle$ dark and heating the qubit.

The slow dynamics lives on the driven pair $\{|+,0\rangle,|-,1\rangle\}$. Cavity loss attaches $-i\kappa/2$ to $|-,1\rangle$, so the non-Hermitian block is
\begin{equation}
H_{\rm slow}=\begin{pmatrix}0&G\\G&-i\kappa/2\end{pmatrix},
\label{eq:Hslow}
\end{equation}
with eigenvalues
\begin{equation}
\lambda_\pm=-\frac{i\kappa}{4}\pm\Omega_s,\qquad
\Omega_s=\sqrt{G^2-\frac{\kappa^2}{16}},
\label{eq:slow_eigs}
\end{equation}
which solve $\lambda(\lambda+i\kappa/2)=G^2$. For $G<\kappa/4$ the slow mode has amplitude decay rate $\Gamma/2$ and population decay rate $\Gamma=\kappa/2-\sqrt{(\kappa/2)^2-4G^2}\approx4G^2/\kappa$, the population Purcell rate of a dressed excitation eliminated adiabatically~\cite{karaev2025}. For $G>\kappa/4$ both eigenvalues have amplitude decay rate $\kappa/4$; the bright amplitude oscillates at $\Omega_s$ and the bright population at $2\Omega_s$, inside an envelope decaying at $\kappa/2$. Blumenthal et al.~\cite{blumenthal2026} operated in this regime. They reported a cooling rate of about $\kappa_r/3.3$ for their memory mode, with $\kappa_r$ the linewidth of the readout mode that drains it. In this secular two-state model the envelope of the slow-manifold population decays at $\kappa/2$ at most, because only one of its two states couples to loss. The bound concerns the asymptotic decay. A finite-time waveform can finish long before the envelope decays.

For a launch from $|+,0\rangle$ under a constant $G>\kappa/4$, the amplitude of the bright state is
\begin{equation}
c_+(t)=e^{-\kappa t/4}\left[\cos(\Omega_st)+\frac{\kappa}{4\Omega_s}\sin(\Omega_st)\right],
\label{eq:bright}
\end{equation}
which vanishes whenever
\begin{equation}
\Omega_st_m=\frac{\pi}{2}+\arctan\frac{\kappa}{4\Omega_s}+m\pi,
\qquad m=0,1,\ldots.
\label{eq:nodes}
\end{equation}
The cavity population peaks before each zero, near $\Omega_st=\pi/2+m\pi$. A pump that ends at a zero leaves no bright amplitude and hands the excitation to the photon mode, where it drains at rate $\kappa$ once the exchange is switched off. The beat-node recipe of Sec.~\ref{sec:waveform} ends the pump at such a zero. For the reference device at $G=1.1\kappa$ the first two zeros lie at $1.07$ and $2.94\,\mu\mathrm{s}$. By comparison, passive decay at the $\kappa/2$ ceiling from a fully bright state of population $1$ needs $7.91\,\mu\mathrm{s}$ to bring the bright population below $0.2\%$; for a computational basis seed, whose bright weight is $1/2$, the corresponding time is $7.03\,\mu\mathrm{s}$. Finite edges, the weak residual drive that the mean pull of the cavity leaves in the displaced frame, Appendix~\ref{sec:models}, and higher transmon levels shift the optimum. The optimized waveform therefore ends the pump before the second node, with a few percent of the bright population left, and relies on the following drain. The drain lowers the bright population to $6.7\times10^{-4}$ before the Rabi tone ramps off.

\subsection{Resolved-sideband conditions and residual estimates}\label{sec:floors}

The sideband is resolved when the cavity linewidth is smaller than the dressed splitting, the exchange is smaller than the dressed splitting, and the dressed splitting is smaller than the anharmonicity. These conditions read $\kappa\ll\Omega_R$, $G\ll\Omega_R$, and $\Omega_R\ll|\alpha|$, and Appendix~\ref{app:A} derives them. Within these conditions, $(G/2\Omega_R)^2$ is the steady-state estimate of the two-state model for a pump long compared with the slow decay. It is the population that the counter-rotating exchange pair admixes into the dark state, Appendix~\ref{app:A}. We use it as a qualitative guide within this waveform family, not as a bound on finite-time control. The residual of a given waveform is set by calibrating the sideband frequency and pump duration, and the dispersive estimate does not predict it to better than a factor of two.

A second floor missed by the estimate appears in the full-coupling model. With the dark dressed state $|-,0\rangle$ as the input, the final $P_e$ stays above the estimate and saturates at about $3\times10^{-4}$ for $\Omega_R/(2\pi)\ge18\,\mathrm{MHz}$, Fig.~\ref{fig:robustness}. The plateau is the Purcell limit of the unfiltered readout port.

The dark state is dark to the exchange only. It still holds half its population in $|e\rangle$, and cavity loss acts on the full cavity field. In the full-coupling model the qubit therefore relaxes through the readout port at the Purcell rate $\Gamma_P=\kappa(g/\Delta)^2$, the inverse of the $1.53\,\mathrm{ms}$ of Table~\ref{tab:box}; the dispersive Lindblad model lacks this channel. In the dressed basis, relaxation takes the dark state to the bright state at the rate $\Gamma_P/4$. Half the population of the dark state sits in $|e\rangle$, and half of the decays from there land in the bright state. The transfer is a heating channel that refills the state the pump has just emptied. The pump can only answer at its $\kappa/2$ ceiling. The rates settle at a steady bright population,
\begin{equation}
P_+=\frac{\Gamma_P/4}{\kappa/2}=\frac{(g/\Delta)^2}{2}=2.1\times10^{-4},
\label{eq:purcellfloor}
\end{equation}
which is approximately independent of $\Omega_R$, $G$, and the waveform in the saturated regime of the two-state model behind Eq.~\eqref{eq:purcellfloor}. No waveform removes this floor, but the floor is not the whole residual. At the reference point the dark-state estimate is $2.3\times10^{-4}$, of the same size. The Purcell term is what remains once a larger Rabi frequency has made that estimate small. The reference waveform shows the split. Its residual exceeds the dispersive value by $2.0\times10^{-4}$, close to the Purcell term. The dispersive value itself already contains the dark-state estimate.

Fig.~\ref{fig:robustness} confirms this reading with model variants. The dispersive curves follow the analytic estimate down to $3\times10^{-5}$. The full-coupling models plateau already with three transmon levels, and five levels give the same height, with or without the residual mean-pull drive, because none of these changes the relaxation channel. In a two-level Jaynes--Cummings device relaxation is the only difference from the dispersive description, and the excess is $0.51$ times $(g/\Delta)^2$, against the $1/2$ of Eq.~\eqref{eq:purcellfloor}. The transmon gives $0.60$ and $0.54$ at $\Omega_R/(2\pi)=24$ and $18\,\mathrm{MHz}$, Appendix~\ref{app:C}, which places the plateau of Fig.~\ref{fig:robustness} somewhat above the dotted line. The scan holds the exchange fixed and, at its largest Rabi frequencies, exceeds the envelope budget of the optimization.

The floor belongs to the port, not to the qubit or the waveform. A bandpass Purcell filter on the readout line suppresses the relaxation channel~\cite{sete2015,spring2025} and can lift the floor, but it must pass the sideband tone as well as the readout band. The tone lies one Rabi frequency below the cavity. The passband must therefore reach that far below the cavity frequency while still rejecting the qubit frequency; this hardware constraint is listed with the conditions of use in Sec.~\ref{sec:rules}. A quantitative filter response requires a specific circuit and is left to future work.

The dark-state estimate sets the design trade-off. Within the waveform family used here the observed residual stays above $(G/2\Omega_R)^2$, so lowering it requires a larger Rabi frequency at fixed exchange. The sideband amplitude is $\varepsilon_{\rm sb}=2\Omega_R|\bar\alpha|$, so a larger Rabi frequency means a smaller displacement, and the $40\,\mathrm{MHz}$ budget on that amplitude forces a smaller exchange and a longer pump. In the analytic description the smallest estimate at fixed budget falls as $\Omega_R^{-4}$ and the exchange as $\Omega_R^{-1}$, as Appendix~\ref{app:A} derives. At the reference linewidth the full-coupling optimum sits at $\Omega_R/(2\pi)=9\,\mathrm{MHz}$, and larger values give worse residuals, as Table~\ref{tab:kappa} shows, because the budget forces the exchange down. The gain promised by the dark-state estimate is then hidden under the Purcell floor, and the longer pump costs more than it returns.

Material decoherence adds a third contribution. The dark state holds half its population in $|e\rangle$, so relaxation and dephasing of the dressed qubit heat rather than help, and the pump must re-cool against them throughout. In the rate model of Appendix~\ref{app:A} their heating rate is $1/(2T_2)$ once cooling saturates at $\kappa/2$, with $T_2^{-1}=(2T_1)^{-1}+T_\varphi^{-1}$. The steady bright population is then $1/(\kappa T_2)$. Throughout, $T_1=300\,\mu\mathrm{s}$ and $T_\varphi=1\,\mathrm{ms}$, so $T_2=375\,\mu\mathrm{s}$. With the angular linewidth $\kappa=2\pi\times0.25\,\mathrm{MHz}$, $\kappa T_2$ is about $590$ and the estimate is $1.7\times10^{-3}$.

The material contribution is an excess over the ideal residual: in the full-coupling model the residual rises from $4.97\times10^{-4}$ to $2.30\times10^{-3}$, an increase of $1.8\times10^{-3}$, and in the dispersive model by $1.9\times10^{-3}$. The two simulations exceed the estimate by six and eleven percent. The estimate assumes that the exchange exceeds $\kappa/4$, that the sideband is resolved, and that the pump lasts long compared with $2/\kappa$. Unlike the dark-state estimate, this contribution falls as $1/\kappa$ at fixed coherence times. The pump rate saturates at $\kappa/2$ while the heating rate is set by $T_1$ and $T_\varphi$, so a larger linewidth lets the pump outrun decoherence.

Taken together, the estimates form a hierarchy. The waveform floor and the Purcell floor set the ideal basis-seed residual near $5\times10^{-4}$. Material decoherence adds $1.80\times10^{-3}$ and thermal photons $0.89\times10^{-3}$ on top. The working-point value is then $P_e=3.20\times10^{-3}$ for the worse basis seed and $3.3\times10^{-3}$ in the worst case over the computational subspace, Sec.~\ref{sec:robustness}. This hierarchy explains why pushing down the waveform floor alone cannot move the realistic residual, and why the material and thermal terms set what the device delivers.

\subsection{Unwinding to the bare ground state}\label{sec:unwind}

Sideband cooling leaves the qubit in the dark dressed state, which has equal bare weights in $|g\rangle$ and $|e\rangle$. The waveform returns it to $|g,0\rangle$ in three steps, Fig.~\ref{fig:principle}(c). First the sideband displacement drains, so the exchange and its Stark shift vanish while the Rabi tone still separates the dressed states by $\Omega_R$. The exchange does not couple the dark state, which therefore passes through unchanged. Then the Rabi tone ramps off and leaves the qubit in the bare superposition $(|g\rangle-|e\rangle)/\sqrt2$. With the exchange off, the dark state is an eigenstate of the remaining qubit drive for every envelope value, so this ramp carries no adiabaticity condition. Its only requirement is the handling of the second excited level, which the DRAG quadrature supplies. Last, a $\pi/2$ pulse locked to the phase of the Rabi tone maps that superposition onto $|g\rangle$.

A phase error $\delta\phi$ of the $\pi/2$ pulse adds $\sin^2(\delta\phi/2)$ to $P_e$, so the $\pi/2$ pulse must stay phase-locked to the Rabi tone. During the drain the Rabi detuning keeps tracking the displacement, $\Delta_q(t)=-2\chi|\bar\alpha(t)|^2$. This is a slow frequency modulation of the XY source, synchronized with the readout envelope. Holding the detuning fixed degrades the residual.

Within the present waveform family, the order of the first two steps matters; see Table~\ref{tab:unwind}. With the displacement drained first, the optimized waveform reaches $P_e=4.97\times10^{-4}$ for the worse of its two basis seeds, the runs started from $|g,0\rangle$ and from $|e,0\rangle$. If the Rabi tone is ramped off while the displacement is still present, the exchange $G=\chi|\bar\alpha|$ remains finite, but the dressed splitting $\Omega_R$ collapses. The splitting is what defines $|\pm\rangle$ and the dark state $|-,0\rangle$. The state is no longer dark. The exchange and the remaining cavity field mix it with components that the $\pi/2$ pulse does not map to $|g,0\rangle$. Ramping the Rabi tone off first leaves $4.56\times10^{-2}$, and switching both tones off together $4.38\times10^{-2}$. These values are of the order of the bright population that the pump leaves between its beats, $3.0\%$ and $5.6\%$ for the two seeds, which the drain removes.

The bright population at the end of the pump does not by itself explain these residuals. Lengthening the pump by $0.40\,\mu\mathrm{s}$ to its next node brings the bright population at the end of the pump down to $0.18\%$. Ramping the Rabi tone off first still leaves $1.2\times10^{-2}$ with the $\pi/2$ phase re-optimized. Slowing that ramp-off from $0.2$ to $2\,\mu\mathrm{s}$ raises the residual from $1.2$ to $2.6\times10^{-2}$. Starting from the dark dressed state, which holds no bright population, leaves $1.4\times10^{-3}$ when the Rabi tone is ramped off first, against $4.5\times10^{-4}$ for draining first. The order therefore matters on its own: draining first removes $G$ while $\Omega_R$ keeps the dressed basis defined, so the dark state passes unchanged.

\begin{figure}[!t]
\includegraphics[width=\columnwidth]{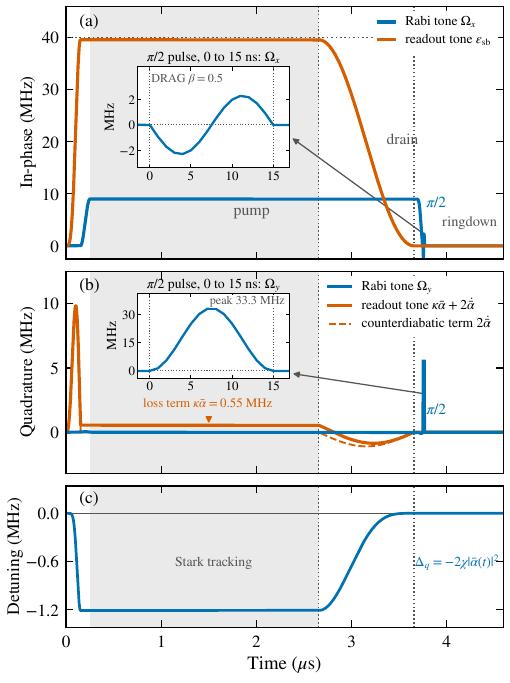}
\caption{Optimized reset waveform in the full-coupling model, for the first $4.6\,\mu\mathrm{s}$ of the $6\,\mu\mathrm{s}$ sequence. Both tones are complex envelopes, split here into in-phase and quadrature parts. (a) In-phase parts: the Rabi envelope $\Omega_x$ and the readout amplitude $2\delta_{\rm sb}\bar\alpha$, which equals $\varepsilon_{\rm sb}$ on the plateau. The pump plateau is shaded, and the dotted lines mark the end of the pump and of the drain. (b) Quadrature parts: the Rabi envelope $\Omega_y$ and the readout component $\kappa\bar\alpha+2\dot{\bar\alpha}$ of Eq.~\eqref{eq:port}, the loss term $\kappa\bar\alpha$ plus the counterdiabatic term $2\dot{\bar\alpha}$, shown dashed. Insets, marked by arrows: the two envelopes of the final $\pi/2$ pulse over its $15\,\mathrm{ns}$, each in the panel of its part. The pulse acts about an axis a quarter turn from the Rabi tone, so its $\sin^2$ envelope of peak $33.3\,\mathrm{MHz}$ lies along $\Omega_y$ and runs off scale in the main panel. (c) Tracked detuning $\Delta_q(t)=-2\chi|\bar\alpha(t)|^2$ of the Rabi tone.}
\label{fig:opt}
\end{figure}
The nodal pump is no alternative for either order: with the drain kept as optimized, draining first at the nodal pump leaves $1.6\times10^{-2}$, because the drain is timed to the beat of the optimized pump and does not fit the lengthened one. Omitting the $\pi/2$ pulse leaves roughly half the population excited. Material relaxation and dephasing add a few times $10^{-3}$ to the first row and leave the others nearly unchanged. The cavity-initialization sequence of Ref.~\cite{blumenthal2026} uses the reversed order, because its target is the cavity mode rather than the qubit, Sec.~\ref{sec:boundary}.

\subsection{Optimized waveform}\label{sec:waveform}

The waveform family follows from the three steps. The sideband tone turns on with a smooth edge $[(1-\cos\pi x)/2]^{p_{\rm sb}}$, where $x\in[0,1]$ is the normalized time across the edge and $p_{\rm sb}$ the edge exponent. The Rabi tone follows, and the displacement is held for the pump duration $t_{\rm pump}$. Then the sideband drains, the Rabi tone ramps off, and the $\pi/2$ pulse acts. The cavity rings down at its rate $\kappa$ once the drives are off, Fig.~\ref{fig:opt}. Both tones are complex envelopes. The readout tone carries the quadrature component $\kappa\bar\alpha+2\dot{\bar\alpha}$ of Eq.~\eqref{eq:port}, which peaks at $9.8\,\mathrm{MHz}$ at the fast turn-on and stays below $1\,\mathrm{MHz}$ in magnitude at the slow drain, Fig.~\ref{fig:opt}(b). The Rabi tone carries its DRAG quadrature and the tracked detuning, Fig.~\ref{fig:opt}(c).

The waveform is parameterized by the edge exponents, pump duration, displacement, Rabi frequency, $\pi/2$ phase, and two DRAG coefficients. It is selected on the $P_e$ of the worse basis seed after ringdown, by coordinate scans in the dispersive model and then by coordinate descent in the full-coupling model. The reported recipe is a local optimum within this family, not a global one. Table~\ref{tab:waveform} in Appendix~\ref{app:C} lists every parameter of the waveform and the propagation.

The optimized waveform drives the qubit at $\Omega_R/(2\pi)=9\,\mathrm{MHz}$ with a cavity displacement $\bar\alpha=2.2$. Its sideband amplitude is then $\varepsilon_{\rm sb}/(2\pi)=39.6\,\mathrm{MHz}$, at the $40\,\mathrm{MHz}$ budget. Of the $6\,\mu\mathrm{s}$ sequence, the turn-on takes $0.25\,\mu\mathrm{s}$ and the pump plateau $2.405\,\mu\mathrm{s}$. The drain takes $1.000\,\mu\mathrm{s}$, the Rabi ramp-off and $\pi/2$ pulse $0.11\,\mu\mathrm{s}$, and the ringdown $2.275\,\mu\mathrm{s}$. The total excludes the cavity pre-drain, which removes the photons left by readout, and any leakage removal, budgeted in Sec.~\ref{sec:rules}.

Of the five recipes of the family propagated in the full-coupling model, Table~\ref{tab:recipes} in Appendix~\ref{app:B}, the optimized one is the shortest that keeps $P_e$ below $5\times10^{-4}$ for both basis seeds. For the worse basis seed it reaches $P_e=4.97\times10^{-4}$, $P_f=1.9\times10^{-6}$, and a cavity residual of $5.4\times10^{-4}$. Over the whole computational subspace the worst case is $P_e=5.46\times10^{-4}$ with a cavity residual of $1.1\times10^{-3}$, Sec.~\ref{sec:robustness}.

The displacement prescribed by Eq.~\eqref{eq:port} is the port-envelope target at the mean dressed frequency, not the instantaneous mean field. The realized $|\alpha_{\rm eff}|^2$ oscillates about $|\bar\alpha|^2=4.84$ during the plateau, with time average $4.94$ and static mean-pull response $5.70$. The calibration of Sec.~\ref{sec:rules} refers to the cavity frequency measured in $|g\rangle$ and to the re-tuned tone. Appendix~\ref{app:B} compares tracking the prescribed field with tracking the realized plateau amplitude.

Relative to the dispersive value $2.96\times10^{-4}$, the basis-seed residual is larger by a factor of $1.7$; Table~\ref{tab:full} collects the same waveform in the four models. Part of the gap appears when the exact charge ladder replaces the harmonic one. The rest, $2.0\times10^{-4}$, is close to the Purcell floor of Eq.~\eqref{eq:purcellfloor}, the one relaxation channel the dispersive model lacks. Restoring the sum-frequency terms at the same exact cavity pull raises $P_e$ by $14\%$ to $5.67\times10^{-4}$. It also raises $P_f$ from $1.9\times10^{-6}$ to $9.7\times10^{-5}$, an excitation to $|f\rangle$ opened by the counter-rotating terms of the exchange through the readout port, Appendix~\ref{app:B}. The dispersive three-level model therefore captures the mechanism and gives an optimistic residual; the full-coupling model is needed for the quoted values and calibration procedure. The propagation keeps five Fock states and five transmon levels at a $2\,\mathrm{ps}$ step. Seven Fock states and a sixth transmon level change the residual negligibly, Appendix~\ref{app:B}.

\begin{figure*}[!t]
\includegraphics[width=\textwidth]{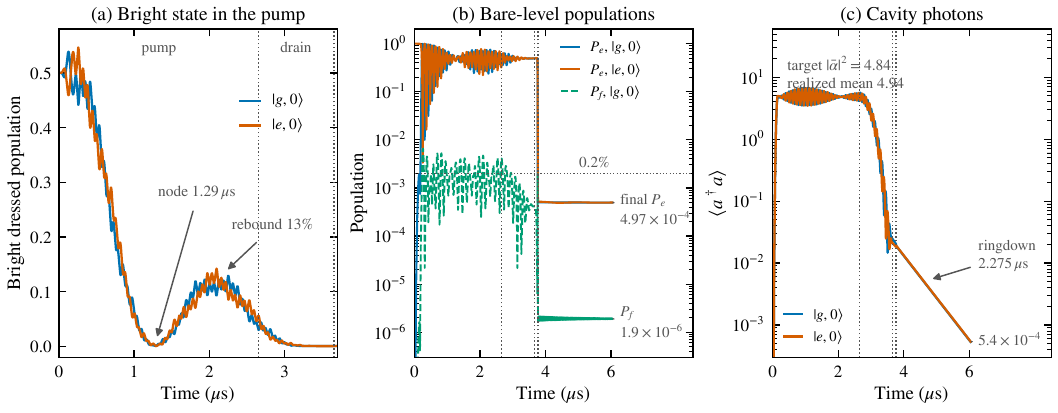}
\caption{Reset dynamics of the optimized waveform in the full-coupling model for the seeds $|g,0\rangle$ and $|e,0\rangle$. (a) Bright dressed population $\langle+|\rho_q|+\rangle$ of the driven pair over the first $3.6\,\mu\mathrm{s}$, with $\rho_q$ the reduced qubit state in the frame of the Rabi tone and $|\pm\rangle$ from Eq.~\eqref{eq:dressedstates} applied to the exact transmon eigenstates. The node falls at $1.29\,\mu\mathrm{s}$, measured from the start of the sequence, and the pump leaves a rebound of $13\%$. (b) Excited-state population $P_e$ on a logarithmic scale over the whole sequence. The second-excited-level population $P_f$ of the $|g,0\rangle$ seed is dashed, the final values are marked for the worse basis seed $|e,0\rangle$, and the dotted line sits at $0.2\%$. (c) Realized mean cavity photon number, including the prescribed displacement and its residual mean-pull dynamics. The target $|\bar\alpha|^2=4.84$ and its plateau average $4.94$ are marked, and the ringdown takes $2.275\,\mu\mathrm{s}$. The vertical dotted lines in all panels mark the end of the pump and of the drain.}
\label{fig:dynamics}
\end{figure*}

Fig.~\ref{fig:dynamics} follows the optimized waveform in the dressed basis. The bright population starts at one half for both seeds, falls in beats through its first node, rebounds once, and decreases through the pump. The drain then weakens the exchange as the displacement falls, reducing the bright population without further rebounds to $6.7\times10^{-4}$ at the end of the drain. The Rabi ramp-off returns the $f$ admixture to its small final value, the $\pi/2$ pulse leaves the quoted $P_e$ and $P_f$, and the ringdown removes the remaining cavity photons.

The slow block also fixes how fast a pump can be. Because $G$ enters Eq.~\eqref{eq:Hslow} linearly, the fastest schedule within the two-state block holds $G$ at its maximum until the bright amplitude first vanishes at $t_1$ of Eq.~\eqref{eq:nodes}, then sets $G$ to zero. The population left in $|-,1\rangle$ is then $\tfrac12 e^{-\kappa t_1/2}$, and it decays passively at rate $\kappa$. The factor one half is the bright weight of a basis seed. The population has already decayed for $t_1$ when the exchange is switched off, which shortens the passive part by $t_1/2$. This sudden-switching schedule is an estimate within the slow model, not a proof of global time optimality. It assumes instantaneous switching, which a bandwidth-limited drive chain does not provide. Reaching a target cavity residual $n_{\rm tgt}$ then takes
\begin{equation}
T_{\rm sw}=\frac{1}{\kappa}\ln\frac{1}{2n_{\rm tgt}}+\frac{t_1}{2}+T_{\rm unw},
\label{eq:tbound}
\end{equation}
where $T_{\rm unw}$ is the unwinding time, about $0.1\,\mu\mathrm{s}$ here. At the reference parameters and $n_{\rm tgt}=5.4\times10^{-4}$ this estimate is about $1\,\mu\mathrm{s}$ shorter than the $6\,\mu\mathrm{s}$ waveform. The difference is the price of finite edges, pulse shaping, and the residual saturation of the full-coupling model.

Each edge is shaped: the cavity drive carries the derivative term of Eq.~\eqref{eq:port}, and the qubit pulses carry DRAG quadratures with coefficient $0.5$. The Rabi turn-on is the edge that needs care. It takes place with the displacement present, so the exchange acts before the dressed splitting is established. Lengthening the turn-on from $0.10$ to $0.20$ and $0.40\,\mu\mathrm{s}$ raises the basis-seed $P_e$ from $4.97\times10^{-4}$ to $8.6\times10^{-4}$ and $1.85\times10^{-3}$. Shortening the turn-on to $0.025\,\mu\mathrm{s}$ raises the residual to $6.5\times10^{-4}$. The ramp-off matters far less. Any duration from $0.024$ to $0.384\,\mu\mathrm{s}$ leaves $P_f$ at $1.9\times10^{-6}$ and $P_e$ between $4.8\times10^{-4}$ and $5.9\times10^{-4}$.

\subsection{Speed, residual, and cavity linewidth}\label{sec:kappa}

The residual estimates of Sec.~\ref{sec:floors} scale differently with the cavity linewidth, so the linewidth decides what a reset can reach. At fixed exchange and Rabi frequency the dark-state estimate $(G/2\Omega_R)^2$ does not contain $\kappa$. The cooling rate grows with $\kappa$ up to $\kappa/2$, and the material estimate $1/(\kappa T_2)$ falls as $1/\kappa$. A larger linewidth therefore lowers the material estimate and the ringdown, at the price of readout bandwidth and Purcell loss, which a bandpass filter can reduce at the qubit~\cite{sete2015,spring2025}. What a given linewidth buys in speed is set by the exchange and the drive budget, Table~\ref{tab:kappa}. Appendix~\ref{app:B} defines the two device families, with the coupling scaled with the linewidth or fixed, and gives the waveform selection, the re-tuning, and the residuals of both models.

In the full-coupling model the re-tuned residuals stay between $5\times10^{-4}$ and $2.4\times10^{-3}$ across the scanned linewidths, and a large part of the gap to the dispersive values is the Purcell floor of Eq.~\eqref{eq:purcellfloor}. The Purcell floor stays at $2.1\times10^{-4}$ in the fixed family. In the scaled family, where the coupling grows as $\sqrt{\kappa}$, it rises to $4.2\times10^{-4}$ at $0.5\,\mathrm{MHz}$ and $8.3\times10^{-4}$ at $1\,\mathrm{MHz}$. For a ringdown shorter than a few cavity lifetimes, the fast waveforms leave large cavity residuals. A longer ringdown removes them at its cost in duration. At the reference linewidth larger Rabi frequencies require a longer pump under the fixed sideband budget, so the gain in the estimate does not repay that pump. The optimized waveform of Sec.~\ref{sec:waveform} remains the shortest tested whose basis-seed $P_e$ stays below $5\times10^{-4}$, at $6\,\mu\mathrm{s}$.

The scan also fixes the design rule of Sec.~\ref{sec:rules}: the linewidth lowers the material estimate $1/(\kappa T_2)$ and the ringdown, while the exchange $G=\chi\bar\alpha$ and the drive budget set the pump. A waveform selected in the dispersive description should be re-tuned and checked in the full-coupling model before it is quoted. The advantage is regime-specific. At larger linewidths the low-residual target needs longer waveforms, and at the widest linewidth scanned no waveform reaches either target. Narrow-linewidth readout cavities are therefore the natural setting.

\section{Relation to existing work}\label{sec:boundary}

Three works use the same Rabi-dressed sideband exchange. Murch et al.~\cite{murch2012} demonstrated cavity-assisted bath engineering on a driven transmon. Karaev et al.~\cite{karaev2025} proposed the exchange for initializing a high-$Q$ cavity mode, and Blumenthal et al.~\cite{blumenthal2026} realized it with the transmon as ancilla. There the deliverable is a cavity mode, so the ancilla is unwound first. The Rabi tone is switched off, a $\pi/2$ pulse calibrated in the Stark-shifted frame returns the ancilla to its ground state, and the sideband drives are then ramped off slowly. The ramp takes longer than $2\pi/\Omega_R$, so that the memory mode returns to vacuum. That order suits the cavity target. The present protocol inverts the target: the qubit is the deliverable and the device has no memory mode. The $\pi/2$ pulse therefore has to act on the bare superposition of a qubit whose exchange with the cavity has been switched off. Draining the displacement first provides that, since $G=\chi|\bar\alpha|$ and its Stark shift vanish while the Rabi tone still separates the dressed states. The dark state passes unchanged, and the ramp-off leaves the bare superposition. With the reversed order, the residual of this waveform rises from $4.97\times10^{-4}$ to $4.6\times10^{-2}$, Sec.~\ref{sec:unwind}. What is added here is the qubit-targeted sequence and the quantification of its order.

Other all-microwave resets differ in mechanism and in rate ceiling. The $\Lambda$ funnel of Ref.~\cite{magnard2018} drives the $e$--$f$ transition while a second tone induces the $|f,0\rangle\to|g,1\rangle$ sideband. The excitation passes through $|f\rangle$ with rate ceiling $\kappa/3$. Its demonstration used a dedicated reset cavity of linewidth $9\,\mathrm{MHz}$ and reached $0.2\%$ in under $500\,\mathrm{ns}$. The pulsed reset of Ref.~\cite{egger2018} uses the same transitions as two sequential pulses. It reports $1.7\%$ residual in $210\,\mathrm{ns}$, with $0.43\%$ at $1\,\mathrm{kHz}$ repetition and a ringdown of eight cavity lifetimes. Both schemes need a calibrated $e$--$f$ drive. The double-drive reset of Ref.~\cite{geerlings2013} drives qubit and cavity on resonance and stabilizes $|g\rangle$ with the cavity in a coherent state, in the strong-dispersive regime $\chi>2\kappa$. Several more add hardware rather than a drive sequence: flux modulation~\cite{zhou2021}, a flux-tunable coupler~\cite{chen2026}, Purcell-filtered broadband cavities~\cite{sunada2022}, engineered environments~\cite{kim2025}, and giant-atom couplings~\cite{hu2024}. More recent architectures combine reset with protective readout~\cite{ding2025}, use a multimode Purcell filter for both reset and readout~\cite{gu2026}, and demonstrate rapid on-chip dissipative reset with leakage removal across twenty qubits~\cite{li2026}. Optimal control has also been applied to transmon readout and reset~\cite{gautier2025}. Table~\ref{tab:literature} collects reported reset times and residuals with their differing definitions, and Table~\ref{tab:hardware} compares the hardware and calibration requirements.

In a common dispersive model at equal linewidth, Table~\ref{tab:compare} lists the first-crossing times of the funnel, the two-pulse reset, and this protocol. They are of the same order, so no speed is claimed for this protocol. The entries are an illustrative, model-dependent benchmark. One metric is used for all three: the time at which the total qubit excitation falls below the target while the cavity holds at most $5\times10^{-4}$ photons. The seed states, drive budget conventions, and optimization freedom differ. The competing times grow with the linewidth, from $18$ to $193\,\mu\mathrm{s}$ for the funnel and from $10$ to $92\,\mu\mathrm{s}$ for the two-pulse reset. The cause is the drive budget, which caps their two-photon sideband matrix element at $g_{\rm sb}/(2\pi)=73\,\mathrm{kHz}$ on this device, far below the dedicated high-bandwidth hardware of their demonstrations.

Material decoherence also weighs more on this protocol than on the funnel. The excitation sits in an equal-weight $|g\rangle$--$|e\rangle$ superposition throughout the pump, while the funnel passes it through $|f\rangle$ briefly. The practical advantage of the present protocol is the hardware it does not need. That advantage is bought with per-qubit calibration, a near-vacuum cavity, and a pre-drain, which Sec.~\ref{sec:rules} quantifies.

A like-for-like benchmark would require a common input set including pre-existing leakage, a common noise model, a common drive budget, a common timing convention including pre-drain and leakage removal, and a common success criterion. Tables~\ref{tab:compare} and \ref{tab:literature} state which of these differ. Such a benchmark, with equally optimized waveforms in the full-coupling model, is left for future work.

\section{Design rules, calibration, and limitations}\label{sec:rules}

\subsection{Design rules}

Four rules follow from the model:
\begin{enumerate}
\item Choose the cavity linewidth for the readout, and place a Purcell filter, which separates the cavity loss from the qubit loss so that the linewidth need not shorten $T_1$~\cite{sete2015,spring2025}.
\item Under a fixed sideband budget, keep the Rabi frequency at the optimum of the two residual estimates, and the exchange above $\kappa/4$.
\item Recalibrate the AC-Stark condition~\eqref{eq:staticcancel} for each operating displacement and track it during the envelope.
\item Unwind drain first: drain the sideband displacement, ramp off the Rabi tone, and apply a $\pi/2$ pulse locked to the Rabi tone. The other orders cost up to two orders of magnitude in residual.
\end{enumerate}
The first rule trades readout speed against reset performance. The linewidth also sets the cooling rate and the material estimate $1/(\kappa T_2)$, quantified in Sec.~\ref{sec:kappa}.

\begin{figure}[!htbp]
\includegraphics[width=\columnwidth]{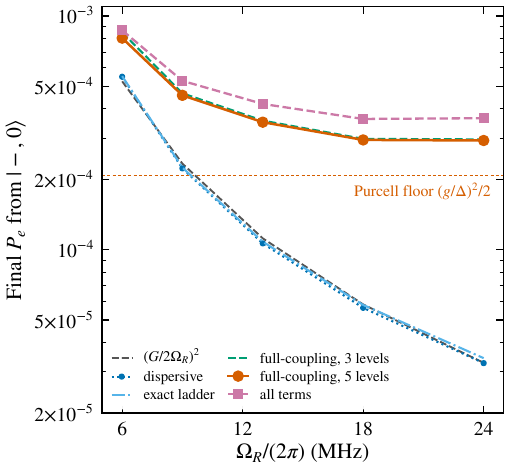}
\caption{Model decomposition of the dark-state residual. Final excited-state population $P_e$ of the reference waveform started from the dark dressed state $|-,0\rangle$, against the Rabi frequency, at fixed exchange $G=1.1\kappa$ and $\bar\alpha=2.2$. The curves are the analytic estimate, the dispersive three-level model with the harmonic and with the exact charge ladder, the full-coupling three- and five-level charge-basis models, and the all-terms model. The plateau of the full-coupling models is the Purcell floor of Eq.~\eqref{eq:purcellfloor}, the relaxation of the qubit through the unfiltered readout port, which the dispersive models lack and which the dotted line marks at $(g/\Delta)^2/2$. The plateau lies somewhat above the dotted line, by the non-dispersive corrections quantified in Appendix~\ref{app:C}, and the all-terms model lies higher still. Subtracting the residual mean-pull linear drive changes the five-level value at $\Omega_R/(2\pi)=24\,\mathrm{MHz}$ only from $2.93\times10^{-4}$ to $3.00\times10^{-4}$, and the result is not drawn. The scan holds the exchange fixed and exceeds the $40\,\mathrm{MHz}$ envelope budget at its largest Rabi frequencies.}
\label{fig:robustness}
\end{figure}

The second rule follows from the two estimates of Sec.~\ref{sec:floors}. Within this waveform family the observed residual stays above $(G/2\Omega_R)^2$, so lowering it requires a larger Rabi frequency at fixed exchange. Under a fixed sideband budget that lengthens the pump. At the reference linewidth the optimum sits at $\Omega_R/(2\pi)=9\,\mathrm{MHz}$, and larger values give worse residuals, Table~\ref{tab:kappa}. The exchange should exceed $\kappa/4$, so that the bright population decays at the $\kappa/2$ ceiling. The pump may then end at a beat node or, as in the optimized waveform, leave a few percent to the drain, and $|\bar\alpha|^2$ must stay well below $n_{\rm crit}$. In the full-coupling model, with the exchange held fixed, the residual saturates at about $3\times10^{-4}$ at large $\Omega_R$, Fig.~\ref{fig:robustness}.

The third rule has a numerical side. At $\bar\alpha=2.2$ the tracked plateau shift is $-2\chi|\bar\alpha|^2/(2\pi)=-1.21\,\mathrm{MHz}$, nine times the dispersive shift. A shift of that size cannot be absorbed into a fixed calibration. The tracked phase follows the prescribed $\bar\alpha(t)$ of Eq.~\eqref{eq:staticcancel} while the cavity field evolves in the full-coupling propagation. Tracking the realized plateau mean $|\alpha_{\rm eff}|^2$ or the static response changes the residual negligibly, so calibrating to the measured mean AC-Stark shift suffices, Appendix~\ref{app:B}.

The regime of use follows from the linewidth scan and the decoherence budget. The ideal residual stays near $10^{-3}$ or below up to $\kappa/(2\pi)=0.75\,\mathrm{MHz}$ and reaches $2.4\times10^{-3}$ at $1\,\mathrm{MHz}$. For the device assumed here, the residual with material decoherence lies between $2.0\times10^{-3}$ and $4.8\times10^{-3}$ at every linewidth of Table~\ref{tab:kappa}. The protocol therefore suits narrow-linewidth readout cavities on qubits whose coherence times exceed the $6\,\mu\mathrm{s}$ of the sequence by about two orders of magnitude, in a processor that does not drive the $e$--$f$ transition. In the common illustrative model, at the widest linewidth scanned, the two targets of Table~\ref{tab:compare}, $0.2\%$ and $0.03\%$, lie beyond this waveform family, Sec.~\ref{sec:boundary}.

Two requirements sit outside the $6\,\mu\mathrm{s}$ reset stage. First, the readout cavity must start near vacuum. An initial occupation of $n_0$ photons costs about $0.05\,n_0$ in $P_e$, Sec.~\ref{sec:robustness}, so readout photons are removed by a pre-drain on the same port before the sequence. A passive pre-drain takes a time $\kappa^{-1}\ln(n_0/n_{\rm tgt})$, and an active cavity reset is faster~\cite{bultink2016,zhao2026}. Second, pre-existing $f$-level population is not cleared: an initial $|f,0\rangle$ stays in $|f\rangle$ with probability $0.993$. Leakage is therefore removed by a separate operation, for example a funnel step~\cite{magnard2018} or a flux-activated leakage-reduction unit where a flux line is available~\cite{lacroix2025}. Neither belongs to the $6\,\mu\mathrm{s}$. Extending the cooling to $|f\rangle$ would require dressing or driving the $e$--$f$ transition, reintroducing an $e$--$f$ calibration. The full operation after readout is thus a pre-drain, leakage removal where needed, and the $6\,\mu\mathrm{s}$ reset stage.

The $40\,\mathrm{MHz}$ envelope budget is a numerical reference scale for the drive envelopes. Converting it into on-chip voltage or power requires the line attenuation, coupling capacitance, and transfer function of a specific device, which are not part of this model.

Taken together, the rules form a selection guide. When a calibrated $e$--$f$ pulse, a dedicated reset resonator, or a tunable element is already available, the funnel, two-pulse, and parametric resets reach sub-microsecond times on their dedicated hardware. When the cavity is broad or the thermal occupation is high, material and thermal errors raise the floor here before any waveform gain appears.

The reference device is a member of a wider device class. At the optimum the resolved-sideband conditions of Sec.~\ref{sec:floors} read $\kappa/\Omega_R=0.028$, $G/\Omega_R=0.031$, and $\Omega_R/|\alpha|=0.037$, so all three inequalities hold with at least an order-of-magnitude margin. The linewidth scan varies $\kappa$ by a factor of four, with the coupling fixed or scaled so that $2\chi=\kappa$. The analytic estimates tie the residual to $\kappa$, $g$, and $\Delta$: material decoherence is estimated by $1/(\kappa T_2)$, the Purcell floor grows as $(g/\Delta)^2/2$, and the drive budget bounds the exchange. A candidate narrow-linewidth device can therefore be screened from these parameters and its available drive budget before any optimization. The trends of Table~\ref{tab:kappa} transfer once the waveform is re-tuned in the full-coupling model. Full maps over detuning, anharmonicity, coupling, and fabrication spread are the next step.

\subsection{Calibration}

The calibration is local to one qubit and one readout cavity, and Appendix~\ref{app:D} gives the six-step procedure with its constraints. In outline, it measures the $|g\rangle$ cavity frequency and the dispersive shift $\chi$, calibrates $\Omega_R$ and places the sideband tone, sets the Rabi detuning from the AC-Stark shift at the operating displacement, and selects the sideband frequency and the pump duration at their residual minima. The $\pi/2$ pulse must stay phase-locked to the Rabi tone, Sec.~\ref{sec:unwind}. The XY line is occupied for about $3.6\,\mu\mathrm{s}$ from turn-on through the $\pi/2$ pulse, which blocks parallel single-qubit gates on a shared line. Resets must therefore be scheduled into readout windows or assigned separate XY lines. Appendix~\ref{app:D} also lists the hardware requirements, sideband crosstalk, and the filter passband.

The sharpest experimental test of the mechanism is the unwinding order rather than the absolute fidelity. With the same waveform, switching the Rabi tone off before draining should leave about $4.6\times10^{-2}$ instead of $5\times10^{-4}$, a difference far above typical readout errors. A minimal experiment therefore prepares the six computational inputs, reads out the $e$ and $f$ populations separately, compares the two unwinding orders, and records the outcome against the target residuals. An absolute end-to-end fidelity test requires in addition the pre-drain and leakage removal discussed above.

On a multi-qubit chip each qubit needs its own sideband frequency, $\Omega_R$, and $\Delta_q$. Reset tones can be frequency-multiplexed on shared lines when the qubit frequencies are separated, with crosstalk setting how many qubits reset in one window. Simultaneous multi-qubit reset, shared-line crosstalk, and scheduling with parallel gates are left for a dedicated study.

\subsection{Decoherence budget and working point}\label{sec:robustness}

To test how the optimized protocol responds to a real device, the full-coupling model gains three dissipation channels. Transmon relaxation at rate $1/T_1$ acts through the charge ladder. Pure dephasing has jump operator $\sqrt{2/T_\varphi}\,{\rm diag}(0,1,2,3,4)$. A thermal cavity bath acts on the physical field $a=\bar\alpha+\delta a$ with jump operators $\sqrt{\kappa(n_{\mathrm{th}}+1)}\,a$ and $\sqrt{\kappa n_{\mathrm{th}}}\,a^\dagger$. The dephasing operator describes a noise that shifts the whole transmon ladder together, as a fluctuation of the Josephson energy does to within the anharmonicity, so the computational coherence decays at $1/T_\varphi$. Purcell relaxation of the qubit through the readout port needs no separate channel: the cavity loss acts on the full field, and this channel is what the dispersive description lacks, Appendix~\ref{app:B}. The device has $T_1=300\,\mu\mathrm{s}$ and $T_\varphi=1\,\mathrm{ms}$, that is, $T_2=375\,\mu\mathrm{s}$. The cavity starts in vacuum, and $n_{\mathrm{th}}$ is the steady bath occupation. Table~\ref{tab:robustness} collects the entries.

Four quantities are reported and kept apart, all after ringdown: the excited-state population $P_e$, the total qubit excitation $P_{\rm exc}=1-\langle g|\rho_q|g\rangle$, the cavity residual $n_{\rm cav}$, and the joint ground-state fidelity $F_{g,0}=\langle g,0|\rho|g,0\rangle$. Here $1-F_{g,0}=P_{\rm exc}+P_{g,n\ge1}$, where $P_{g,n\ge1}$ is the population with the qubit in $|g\rangle$ and at least one cavity photon. Tables quote the worse basis seed unless stated otherwise. The worst case over the computational subspace is given below. The working point is this device with $n_{\mathrm{th}}=10^{-3}$, where the basis-seed $P_e$ is $0.32\%$ and the worst case $0.33\%$.

Material relaxation and dephasing set the dominant contribution. They raise the basis-seed residual from $4.97\times10^{-4}$ to $2.30\times10^{-3}$ while the cavity residual stays close to its ideal value. Because the dark state holds half its population in $|e\rangle$ throughout the pump, the protocol depends more strongly on coherence than the $\Lambda$ funnel, whose excitation passes through $|f\rangle$ only briefly. The contribution follows the heating rate $\Gamma_\varphi/2+\Gamma_1/4$ of Appendix~\ref{app:A} and falls as $1/\kappa$. Already without thermal photons the residual exceeds the $0.2\%$ target at this linewidth.

Thermal photons add a contribution that grows linearly with the occupation. The occupancy $n_{\mathrm{th}}=10^{-3}$~\cite{krinner2019} raises the residual to $1.40\times10^{-3}$ and the cavity residual to $1.54\times10^{-3}$. At the working point, with material decoherence, $n_{\mathrm{th}}=10^{-3}$ gives $3.20\times10^{-3}$. The increment on top of the ideal value is $1.80\times10^{-3}$ from material and $0.89\times10^{-3}$ from thermal photons. The all-terms model at the same point gives $P_e=3.27\times10^{-3}$, $P_f=1.1\times10^{-4}$, and cavity residual $1.6\times10^{-3}$. The sum-frequency terms therefore leave the noisy residual nearly unchanged and raise $P_f$ by a factor of about 7, through the excitation channel of Appendix~\ref{app:B}.

Every quantity above is linear in the input state, so its worst case over the computational subspace follows from six propagations, Appendix~\ref{app:C}. The two basis seeds give the diagonal of a $2\times2$ Hermitian matrix $Q_X$ for each quantity $X$. The cardinal superpositions $|\pm x\rangle=(|g,0\rangle\pm|e,0\rangle)/\sqrt2$ and $|\pm y\rangle=(|g,0\rangle\pm i|e,0\rangle)/\sqrt2$ give its off-diagonal element. The extreme eigenvalues of $Q_X$ bound $X$ over every input state, pure or mixed. Table~\ref{tab:subspace} lists them. At the ideal point the worst case is $P_e=5.46\times10^{-4}$, $P_{\rm exc}=5.48\times10^{-4}$, cavity residual $1.07\times10^{-3}$, and $F_{g,0}=0.998385$. The worse basis seed gives $4.97\times10^{-4}$, $4.99\times10^{-4}$, $5.4\times10^{-4}$, and $0.998963$. The input $|+x\rangle$, the bright dressed state, gives the worst case. The difference lies almost entirely in the cavity term $P_{g,n\ge1}$, a residual cavity field left by the bright component that this input carries in full, not a loss of qubit control. At the working point the worst case is $P_e=3.27\times10^{-3}$ with $F_{g,0}=0.9947$, and in the all-terms model $3.3\times10^{-3}$.

Fig.~\ref{fig:guides} collects the tested waveforms in the plane of total duration and residual of the worse basis seed. Every tested waveform shorter than the optimized one leaves a larger residual. The waveform was optimized on the worse basis seed. Optimizing instead for the smallest eigenvalue of the fidelity matrix changes only the ringdown, which removes the cavity term. Lengthening the ringdown from $2.275$ to $3.25\,\mu\mathrm{s}$ raises that eigenvalue from $0.9984$ to $0.9992$ at the ideal point and from $0.9947$ to $0.9955$ at the working point. The total duration is then $7\,\mu\mathrm{s}$ instead of $6\,\mu\mathrm{s}$, with $P_e$ unchanged, whereas a longer drain raises $P_e$, Appendix~\ref{app:C}.

An imperfect pre-drain raises the cost through residual cavity photons. A coherent cavity field of mean occupation $n_0=0.01$ raises the basis-seed $P_e$ from $4.97\times10^{-4}$ to about $10^{-3}$, so the cavity should be drained to that level before the sequence, Table~\ref{tab:coverage}. A passive pre-drain takes $4.4\,\mu\mathrm{s}$ from ten photons at the reference linewidth. The estimated latency from the end of readout is then about $10.5\,\mu\mathrm{s}$, of which $6\,\mu\mathrm{s}$ is the reset stage, and leakage removal is extra.

The model is that of one qubit and one readout cavity with Markovian channels. Non-Markovian charge and flux noise, a non-Markovian control-chain response, crosstalk, and measurement-induced transitions remain outside it. Mixed input states are covered by linearity of the reset map. The independent checks of Appendix~\ref{app:C} cover the static device parameters and the dispersive propagation, not the full-coupling propagation. The full-coupling propagation is cross-checked only against a second implementation of the same generators.

\section{Conclusions}\label{sec:conclusion}

In simulation, the readout-cavity loss of a fixed-frequency transmon can act as a resolved sideband pump that resets the computational subspace, provided the cavity starts near vacuum. A resonant Rabi tone dresses the qubit, and a red sideband tone converts the dispersive coupling into an effective exchange $G=\chi|\bar\alpha|$. Cavity loss pumps the dressed doublet into its dark state, and a calibrated sequence drains the displacement, ramps the Rabi tone off, and applies a phase-locked $\pi/2$ pulse to reach $|g,0\rangle$. In the full-coupling qubit-cavity Hamiltonian an optimized waveform does this in $6.04\,\mu\mathrm{s}$ at $\kappa/(2\pi)=0.25\,\mathrm{MHz}$, including ringdown. Optimized on the worse basis seed and evaluated over the whole computational subspace, it gives at the ideal point a worst-case excited-state population of $5.46\times10^{-4}$ and a joint ground-state fidelity $0.9984$. At the working point with $T_1=300\,\mu\mathrm{s}$, $T_\varphi=1\,\mathrm{ms}$, and thermal occupancy $10^{-3}$, $P_e=3.27\times10^{-3}$ with fidelity $0.9947$.

Table~\ref{tab:realism} collects the ideal and working-point values and shows that the hierarchy, rather than the waveform floor alone, sets what a device delivers. The ideal residual has two parts of similar size: the dark-state admixture and the Purcell relaxation of the qubit through the unfiltered readout port. The second, about $(g/\Delta)^2/2$, is waveform-independent and can be reduced by a bandpass Purcell filter that passes the sideband tone. Material decoherence and thermal photons, not the waveform, set the working point. The linewidth scan shows that a waveform selected in the dispersive description does not transfer unchanged to the full-coupling model.

The protocol trades speed for hardware. Its exchange, Stark condition, and rate are those of cavity-assisted bath engineering. Its own element is the drain-first unwinding, which lowers the residual by up to two orders of magnitude against the reversed order. It uses only the existing XY and readout lines and needs no calibrated pulse on the second excited transition, no dedicated cavity, and no tunable element. In return it needs per-qubit calibration of the sideband frequency, the Rabi amplitude, the pump duration, and the $\pi/2$ phase. It also needs a cavity near vacuum, a pre-drain of a few microseconds after readout, and separate leakage removal. The reset stage holds the XY line for about $3.6\,\mu\mathrm{s}$ and suits narrow-linewidth readout cavities with long coherence times where the $e$--$f$ transition is not to be driven. At wider linewidths it loses its low residual before it gains any speed, and the choice then falls to the other schemes.

These simulations treat one qubit coupled to one readout cavity. Shared-line crosstalk, simultaneous multi-qubit operation, and gate scheduling are not included. The results rest on one device point, one local waveform optimum, and a single implementation of the full-coupling propagation. Independent validation of the full-coupling propagation, broader parameter maps, joint readout-to-reset propagation, and experimental tests of the two unwinding orders remain for future work. Maintaining the phase lock between the Rabi tone and the $\pi/2$ pulse across thermal cycles is the main experimental burden of a demonstration. Combining the exchange with a Purcell-filtered broadband readout cavity, a thermalized readout chain, and crosstalk-aware scheduling is the natural next step toward reset as a routine primitive in fixed-frequency processors.

\begin{acknowledgments}
This work was supported by the National Natural Science Foundation of China under Grant No.~12674609, by the Guangdong Provincial Key Laboratory of Computility Microelectronics under Grant No.~2024B1212010007, and by the Characteristic Innovation Project of the Guangdong Provincial Department of Education under Grant No.~2026KTSCX106.
\end{acknowledgments}

\section*{AI Use Disclosure}

The authors used DeepSeek-V4.1-Flash for language editing of the manuscript and verified all results and take full responsibility for the work.

\section*{Author Contributions}

All authors contributed equally to this work. The authors conceived and performed the work and wrote the manuscript.

\section*{Data Availability Statement}

Source data and supporting code for the findings of this study, including source data for the figures, are available in the Zenodo repository at \url{https://doi.org/10.5281/zenodo.25440067}. All parameters, assertions, and numerical methods are documented in Appendix~\ref{app:C}.

\section*{Conflicts of Interest}

The authors declare no competing interests.

\appendix

\section{Sideband-cooling derivation details}\label{app:A}

\subsection{Dispersive reduction and the selection rule}\label{sec:dispersive}

The starting point is the dispersive two-level model of Refs.~\cite{karaev2025,murch2012},
\begin{equation}
\begin{aligned}
H_{\rm lab}/\hbar&=\frac{\omega_q}{2}\sigma_z+\bar\omega_r a^\dagger a-\chi a^\dagger a\,\sigma_z\\
&\quad+\Omega_R\cos(\omega_Rt)\,\sigma_x+\varepsilon_{\rm sb}\cos(\omega_{\rm s} t)(a+a^\dagger),
\end{aligned}
\end{equation}
with the Rabi tone at $\omega_R=\omega_q+\Delta_q$ and the sideband tone at $\omega_{\rm s}=\bar\omega_r-\Omega_R$. Here $\sigma_z=|e\rangle\langle e|-|g\rangle\langle g|$ and $\sigma_x=|g\rangle\langle e|+|e\rangle\langle g|$ are the computational Pauli operators. In the frames rotating at the two tones the Hamiltonian becomes
\begin{equation}
\begin{aligned}
\frac{H}{\hbar}={}&-\frac{\Delta_q}{2}\sigma_z+\frac{\Omega_R(t)}{2}\sigma_x
+\delta_{\rm sb} a^\dagger a-\chi a^\dagger a\,\sigma_z\\
&+\varepsilon(t)a+\varepsilon^*(t)a^\dagger,
\end{aligned}
\label{eq:HrotC}
\end{equation}
in the convention of the dispersive Hamiltonian below and without a separate vacuum shift. In Eq.~\eqref{eq:HrotC} the $\Omega_R$ without an argument is the fixed offset of the mean cavity frequency from the sideband tone. The Rabi envelope carries the argument.

Second-order perturbation theory in $g$ for the coupling of Eq.~\eqref{eq:Hlab} gives the dispersive Hamiltonian
\begin{equation}
\begin{aligned}
\frac{H_{\rm disp}}{\hbar}&=\sum_j\tilde\omega_j|j\rangle\langle j|
+\Big(\bar\omega_r+\sum_j s_j|j\rangle\langle j|\Big)a^\dagger a,\\
s_j&=g^2\left[\frac{n_{j,j+1}^2}{\bar\omega_r-\omega_q^{(j)}}
+\frac{n_{j-1,j}^2}{\omega_q^{(j-1)}-\bar\omega_r}\right],
\end{aligned}
\label{eq:Hdisp}
\end{equation}
where $\tilde\omega_j$ are the Lamb-shifted level frequencies, $\omega_q^{(j)}=\omega_{j+1}-\omega_j$, and $n_{-1,0}=0$. The coefficient $s_j$ is the cavity pull of level $j$ in the rotating-wave exchange approximation. The full-coupling-model pull of Eq.~\eqref{eq:pull} includes all levels and the counter-rotating virtual transitions. The dispersive shift of the computational transition is half the difference of the two lowest pulls, $2\chi=s_0-s_1$. For a harmonic ladder this gives
\begin{equation}
\chi=-\frac{g^2\alpha}{\Delta(\Delta+\alpha)},
\label{eq:chi}
\end{equation}
which with $g/(2\pi)=48.30\,\mathrm{MHz}$ yields $\chi/(2\pi)=0.125\,\mathrm{MHz}$, so that $2\chi=\kappa$. For the reference transmon $\alpha<0$ and $\Delta<0$, so $\chi>0$.

For the transmon itself the closed form is not exact, because $2\chi$ is the small difference of the two larger pulls $s_0$ and $s_1$. The exact transmon coupled with $g/(2\pi)=48.30\,\mathrm{MHz}$ has $2\chi/(2\pi)=0.351\,\mathrm{MHz}$. The coupling whose exact pull equals $0.25\,\mathrm{MHz}$ is $g/(2\pi)=40.78\,\mathrm{MHz}$ with the sum-frequency terms dropped and $41.45\,\mathrm{MHz}$ with them kept. In the two-level truncation, with the Lamb shift absorbed into $\omega_q$, Eq.~\eqref{eq:Hdisp} is the standard dispersive Hamiltonian
\begin{equation}
\frac{H_0}{\hbar}=\frac{\omega_q}{2}\sigma_z+\bar\omega_r a^\dagger a-\chi a^\dagger a\,\sigma_z,
\label{eq:dispersive}
\end{equation}
in the computational basis. Its cavity frequency $\bar\omega_r$ is the mean of the cavity frequencies dressed by $|g\rangle$ and $|e\rangle$. For the reference device $\bar\omega_r/(2\pi)=6.9999\,\mathrm{GHz}$.

The waveform model of the dispersive description keeps the second excited state. It follows the photon-number and readout conventions of Refs.~\cite{clerk2010,sete2015,spring2025,sank2016} and the pulse-shaping conventions of Refs.~\cite{motzoi2009,hyyppa2024}. It writes the pull operator as the diagonal matrix $S={\rm diag}(\chi,-\chi,\chi_f)$ relative to the mean cavity frequency. For the harmonic ladder, Eq.~\eqref{eq:Hdisp} gives $\chi_f=-2.419\chi$. The exact charge ladder gives $\chi_f=-2.63\chi$. It drives the charge ladder $b=|g\rangle\langle e|+\sqrt2|e\rangle\langle f|$.

The doublet gap is not an independent calibration parameter. Let $\Delta_0=|\Delta|$, with $\Delta_0/(2\pi)=2.000\,\mathrm{GHz}$, be the nominal detuning between the bare transmon frequency and the cavity frequency measured with the qubit in $|g\rangle$. In the subspace of $|\tilde e,0\rangle$ and $|\tilde g,1\rangle$ the splitting is $\omega_{\rm D}=\Delta_0+g^2/\Delta_0$, that is, $\omega_{\rm D}/(2\pi)=2.0008\,\mathrm{GHz}$ for the reference device. The excess is $g^2/(2\pi\Delta_0)=0.831\,\mathrm{MHz}$, about three cavity linewidths. It equals the pull of the cavity by the qubit in $|g\rangle$, the offset between the bare cavity frequency and the measured $|g\rangle$ cavity frequency. The sideband tone is referenced to this measured $|g\rangle$ cavity frequency, so the $0.831\,\mathrm{MHz}$ excess is included automatically once the cavity frequency is measured in $|g\rangle$ and the dispersive shift $\chi$ is known.

The doublet is closed against every weak transverse linear drive. Both states carry one excitation. The single-quantum operators $\sigma_x=|g\rangle\langle e|+|e\rangle\langle g|$ and $a+a^\dagger$ map the doublet subspace onto zero- and two-excitation states, so the matrix element between $|\tilde e,0\rangle$ and $|\tilde g,1\rangle$ vanishes identically. The rule follows from the parity of the excitation number at the charge sweet spot. It is confirmed numerically, with matrix elements below $10^{-15}$.

\subsection{Displacement, Stark cancellation, and dressed exchange}\label{sec:frames}

In the protocol, two microwave tones drive the circuit. The sideband tone at frequency $\omega_{\rm s}$ enters the readout port and, with its carrier removed, reads $\varepsilon(t)a+\varepsilon^*(t)a^\dagger$. The Rabi tone at $\omega_R=\omega_q+\Delta_q$ enters the XY port and drives the charge ladder. In the frames rotating at the two tones, the cavity field is separated into a classical displacement and a fluctuation, $a=\bar\alpha(t)+\delta a$. In the frame of the sideband tone the mean field obeys $d\langle a\rangle/dt=-(i\delta_{\rm sb}+\kappa/2)\langle a\rangle-i\varepsilon^*$, so prescribing a real displacement gives the port envelope of Eq.~\eqref{eq:port}. With that envelope the linear fluctuation terms cancel identically. These are the time-dependent gauge term of the displacement, the drive term, the transformed loss term, and the $\delta_{\rm sb}\bar\alpha(\delta a+\delta a^\dagger)$ term. The displaced-frame Hamiltonian in the three-level model is
\begin{equation}
\begin{aligned}
\frac{H_{\rm d}}{\hbar}={}&\alpha|f\rangle\langle f|-\Delta_q N_q+\frac{\Omega_R(t)}{2}(b+b^\dagger)
+\delta_{\rm sb}\,\delta a^\dagger\delta a\\
&+S\Big[\bar\alpha^2+\bar\alpha(\delta a+\delta a^\dagger)+\delta a^\dagger\delta a\Big],
\end{aligned}
\label{eq:Hd}
\end{equation}
with $N_q=|e\rangle\langle e|+2|f\rangle\langle f|$ and $S={\rm diag}(\chi,-\chi,\chi_f)$.

With this $S$ the cavity displacement shifts $|g\rangle$ by $+\chi|\bar\alpha|^2$ and $|e\rangle$ by $-\chi|\bar\alpha|^2$. The signs are those of the $+\chi$ and $-\chi$ cavity shifts in Fig.~\ref{fig:circuit}, so the computational transition moves by $-2\chi|\bar\alpha|^2$. In the frame of the Rabi tone the static coefficient of $\sigma_z=|e\rangle\langle e|-|g\rangle\langle g|$ is $\Delta_q/2+\chi|\bar\alpha|^2$. Setting it to zero gives $\Delta_q=-2\chi|\bar\alpha|^2$, Eq.~\eqref{eq:staticcancel}. For a prescribed time-dependent $\bar\alpha(t)$ the cancellation is applied quasi-statically as $\Delta_q(t)=-2\chi|\bar\alpha(t)|^2$. The phase-matched port envelope absorbs the remaining linear fluctuation terms. In the frame of the Rabi tone the condition leaves $|g\rangle$ and $|e\rangle$ at the same energy. The second excited level, however, keeps a residual shift above both. This shift is $0.581\chi|\bar\alpha|^2$ for the harmonic ladder of the dispersive description and $0.371\chi|\bar\alpha|^2$ with the exact charge ladder of the full-coupling model.

This condition is the AC-Stark compensation introduced by Murch et al.~\cite{murch2012}. Their supplementary material writes it as $\Delta_q+\chi(2\bar n)=0$ with $\bar n=|\bar\alpha|^2$, after the Lamb shift is absorbed into the qubit frequency. Reference~\cite{karaev2025} writes its dispersive term as $-\chi a^\dagger a\,\sigma_z$ with Pauli matrices, so that one cavity photon shifts the qubit transition by $2\chi$. It prints the Stark condition $\Delta_q=-\chi(|\bar\alpha|^2+1)$, which includes the vacuum term $\chi$. The displacement-dependent part of that condition is therefore half the shift of Eq.~\eqref{eq:staticcancel}. The Hamiltonian that this reference prints implies $\Delta_q=-\chi(1+2|\bar\alpha|^2)$, which agrees with Eq.~\eqref{eq:staticcancel} up to the vacuum term. The experiment of Ref.~\cite{blumenthal2026} calibrated the Stark shift empirically.

The rotation to the dressed basis leaves a residual transverse term rotating at $\Omega_R$. The rotating-wave approximation drops this term. The counter-rotating exchange pair at $2\Omega_R$ is dropped separately. Appendix~\ref{app:C} records the size of these residuals.

In the interaction picture the exchange is read off Eq.~\eqref{eq:Hd}. With the Stark condition imposed, the first two terms of Eq.~\eqref{eq:Hd} define the free evolution, $H_0/\hbar=(\Omega_R/2)\tau_z+\delta_{\rm sb}\,\delta a^\dagger\delta a$. The operators evolve as $\delta a(t)=\delta a\,e^{-i\delta_{\rm sb}t}$, $\delta a^\dagger(t)=\delta a^\dagger e^{i\delta_{\rm sb}t}$, $\tau_+(t)=\tau_+e^{i\Omega_Rt}$, and $\tau_-(t)=\tau_-e^{-i\Omega_Rt}$. The off-diagonal part of $S$ is $\chi(\tau_++\tau_-)$ in the dressed basis. At resonance $\delta_{\rm sb}=\Omega_R$ the two terms $\chi\bar\alpha\,\delta a\,\tau_+$ and $\chi\bar\alpha\,\delta a^\dagger\tau_-$ carry no time dependence. The swapped pair $\chi\bar\alpha\,\delta a\,\tau_-$ and $\chi\bar\alpha\,\delta a^\dagger\tau_+$ oscillates at $\Omega_R+\delta_{\rm sb}=2\Omega_R$. The photon-number terms $\chi\,\delta a^\dagger\delta a(\tau_++\tau_-)$ oscillate at $\Omega_R$. Keeping the stationary terms gives Eq.~\eqref{eq:exchange}, with the dressed operators defined in Eqs.~\eqref{eq:dressedstates} and \eqref{eq:rabiblock}.

\subsection{Resolved-sideband conditions, residual estimates, and single-tone response}\label{sec:floorsA}

Three inequalities make the sideband resolved, in direct analogy with resolved sideband cooling of a trapped ion~\cite{leibfried2003,leibrandt2009}. The cavity linewidth must be smaller than the dressed splitting. The cavity line then selects the red sideband and suppresses the blue one by $(\kappa/4\Omega_R)^2=4.8\times10^{-5}$. The analogue is an optical linewidth narrower than the sideband spacing. The exchange must be smaller than the dressed splitting. Their ratio is the analogue of the Lamb-Dicke factor. The dressed splitting must be smaller than the anharmonicity, so that the Rabi tone admixes little of $|f\rangle$ into the dressed states. Numerical values of these ratios at the reference point are given in Sec.~\ref{sec:rules} and Appendix~\ref{app:E}.

The counter-rotating pair at $2\Omega_R$ mixes $|+,1\rangle$ into the dark state with amplitude $G/(2\Omega_R)$ and population $(G/2\Omega_R)^2=2.3\times10^{-4}$ at the reference point. Within the constant-envelope dispersive description this admixture is bare excitation once the drives are off, so it survives the pump however long the pump lasts. The estimate assumes a resolved sideband, $\Omega_R\gg G$ with $G/(2\Omega_R)=0.015$ at the reference point. It also assumes a pump long compared with the slow decay, so that the steady state is approached.

The sideband amplitude used in this work is capped at $40\,\mathrm{MHz}$. Under the sideband budget $\varepsilon_{\rm sb}=2\Omega_R|\bar\alpha|\leq\epsilon_{\rm max}$ the smallest estimate is $\big(\chi\epsilon_{\rm max}/4\Omega_R^2\big)^2$. It falls as $\Omega_R^{-4}$. The exchange falls as $\Omega_R^{-1}$. In the weak-coupling regime the cooling slows as $\Omega_R^{-2}$. For the reference device at $\epsilon_{\rm max}/(2\pi)=40\,\mathrm{MHz}$ the estimate is $2.4\times10^{-4}$ at $\Omega_R/(2\pi)=9\,\mathrm{MHz}$ and $1.5\times10^{-5}$ at $18\,\mathrm{MHz}$, with $G=1.1\kappa$ and $0.55\kappa$, respectively.

A long pump in the three-level dispersive model shows how closely the steady state approaches the estimate. From $|e,0\rangle$, with a $20\,\mu\mathrm{s}$ pump at $\Omega_R/(2\pi)=9\,\mathrm{MHz}$ and $G/\kappa=1.1$, the bright dressed population is $3.0\times10^{-4}$, against the estimate $2.3\times10^{-4}$. The population $P_f$ is $3.6\times10^{-4}$. The ratio of the bright population to $(G/2\Omega_R)^2$ falls from about $5$ at $G/\kappa=0.3$ to $1.04$ at $G/\kappa=3$. The estimate $(G/2\Omega_R)^2$ is therefore approached at large $G$. A larger displacement speeds the pump and at the same time raises this estimate.

Material decoherence adds a third contribution. The dressed qubit is cooled at the rate $\Gamma_-=4G^2/\kappa+\Gamma_\varphi/2+\Gamma_1/4$ and heated at the rate $\Gamma_+=G^2\kappa/[(\kappa/2)^2+4\Omega_R^2]+\Gamma_\varphi/2+\Gamma_1/4$~\cite{murch2012}. Here $\Gamma_1=1/T_1$ and $\Gamma_\varphi=1/T_\varphi$. Once the cooling rate saturates at $\kappa/2$, the steady bright population is $(\Gamma_\varphi/2+\Gamma_1/4)/(\kappa/2)=1/(\kappa T_2)$. For $T_1=300\,\mu\mathrm{s}$ and $T_\varphi=1\,\mathrm{ms}$ this is $1.7\times10^{-3}$. The simulated excess over the ideal residual is $1.8\times10^{-3}$ in the full-coupling model and $1.88\times10^{-3}$ in the dispersive one.

A natural simplification would drop the Rabi tone and drive the readout port at the doublet gap $\omega_{\rm D}$, the qubit--cavity detuning. At first order such a drive has zero matrix element between $|g,0\rangle$ and the closed doublet, by the selection rule of Sec.~\ref{sec:selection}. At second order a single-frequency drive exchanges two quanta with the system. Absorbing one and emitting one has zero net energy, and absorbing two supplies $2\hbar\omega_{\rm D}$. Neither equals the gap $\hbar\omega_{\rm D}$. In the frame rotating at $\omega_{\rm D}$ the drive is static. Its matrix elements onto the doublet vanish identically, so a population placed in the doublet stays there. A numerical propagation in the dispersive three-level model at the $40\,\mathrm{MHz}$ reference amplitude for $2\,\mathrm{ms}$ leaves $0.9994$ of the population in the doublet. One tone at the doublet gap therefore cannot take the excitation out of the doublet at any power that keeps the dispersive description valid. A second, near-resonant drive must dress the qubit. That is the role of the Rabi tone.

\section{Waveform models and numerical checks}\label{app:B}

This appendix defines the model variants used for checks. It reports the propagation and convergence of the full-coupling model. It then compares the waveform recipes, the three-protocol first-crossing comparison, the reported reset values, and the linewidth scan.

\begin{table*}[!htbp]
\caption{Recipe parameters and final errors of the Rabi-driven protocol at cavity linewidth $\kappa/(2\pi)=0.25\,\mathrm{MHz}$ and dispersive shift $\chi/(2\pi)=0.125\,\mathrm{MHz}$. The baseline and the three intermediate recipes use Rabi frequency $\Omega_R/(2\pi)=8\,\mathrm{MHz}$. The optimized recipe uses $9\,\mathrm{MHz}$. Each envelope stays at or below the $40\,\mathrm{MHz}$ reference scale, the peak envelope amplitude divided by $2\pi$. Here $t_{\rm pump}$ is the pump duration and $\bar\alpha$ is the cavity displacement amplitude. Worst $P_e$ is the larger excited-state population of the two basis seeds $|g,0\rangle$ and $|e,0\rangle$ in the full-coupling model. $P_f$ is the second-excited-level population, and the cavity residual is the mean fluctuation photon number after ringdown. The optimized row is also the optimized waveform of Table~\ref{tab:kappa}.}
\label{tab:recipes}
\footnotesize
\setlength{\tabcolsep}{4pt}
\begin{tabular}{@{}lrrrrrr@{}}
\toprule
Recipe & $t_{\rm pump}$ ($\mu$s) & $\bar\alpha$ & Total ($\mu$s) & $P_e$ & $P_f$ & Cavity residual \\
\midrule
baseline & 7.8 & 0.80 & 12.00 & $2.00\times10^{-3}$ & $7.10\times10^{-4}$ & $2.95\times10^{-5}$ \\
beat-node & 7.8 & 0.95 & 9.83 & $4.88\times10^{-4}$ & $3.99\times10^{-5}$ & $1.33\times10^{-4}$ \\
short-pump & 6.0 & 1.13 & 7.53 & $4.97\times10^{-4}$ & $3.99\times10^{-5}$ & $9.12\times10^{-4}$ \\
flat-top & 6.0 & 1.13 & 7.53 & $4.99\times10^{-4}$ & $<10^{-7}$ & $9.13\times10^{-4}$ \\
optimized & 2.405 & 2.20 & 6.04 & $4.97\times10^{-4}$ & $1.9\times10^{-6}$ & $5.4\times10^{-4}$ \\
\bottomrule
\end{tabular}
\end{table*}

\subsection{Full-coupling-model propagation and convergence}

The full-coupling model is propagated with the fixed-step fourth-order Runge-Kutta scheme RK4, at $\Delta t=2\,\mathrm{ps}$ for the final numbers and $5\,\mathrm{ps}$ for the scans. The Fock, or photon-number, space of the fluctuation mode is truncated to $N_{\rm ph}=5$ states, and the transmon has five levels. The all-terms model uses $1\,\mathrm{ps}$. A step of this size resolves the exchange terms, which oscillate at the qubit-cavity detuning of about $2\,\mathrm{GHz}$. At $20$ and $10\,\mathrm{ps}$ the fourth-order step would leave a negative eigenvalue of the final density matrix, $-1.5\times10^{-4}$ and $-4.6\times10^{-6}$. Either is comparable to or larger than the $f$-level population. At $2\,\mathrm{ps}$ the smallest eigenvalue is $-3.8\times10^{-11}$. Increasing the step from $2$ to $5\,\mathrm{ps}$ shifts the residual by $5.8\times10^{-5}$ in relative terms. Decreasing it to $1\,\mathrm{ps}$ shifts it by $8.9\times10^{-7}$. Seven Fock states instead of five change the residual by $1.9\times10^{-8}$, and a sixth transmon level by $2.0\times10^{-7}$, while $P_f$ stays at $1.88\times10^{-6}$ to the displayed precision. The implementation is a sparse-row kernel. It applies the few nonzeros of every operator to a padded, transposed density matrix. Against a direct dense propagation of the same generators, the largest entrywise difference of the final density matrix is $2.8\times10^{-15}$ after $0.4\,\mu\mathrm{s}$, with material relaxation, dephasing, and thermal photons switched on. The two implementations check each other channel by channel.

In these runs the full-coupling model carries material relaxation through the charge ladder, pure dephasing $L_\varphi=\sqrt{2/T_\varphi}\,{\rm diag}(0,1,2,3,4)$, and a thermal bath on the physical cavity field $a=\delta a+\bar\alpha$ with rates $\kappa(n_{\mathrm{th}}+1)$ and $\kappa n_{\mathrm{th}}$.

The dephasing operator describes a noise that displaces the transition frequencies of the whole ladder together, as a fluctuation of the Josephson energy does to within the anharmonicity. Under it the coherence of levels $j$ and $k$ decays at $(j-k)^2/T_\varphi$. The computational coherence therefore decays at $1/T_\varphi$, and the coherence of $|g\rangle$ with $|f\rangle$ four times faster. A second form puts unit weights on the four excited levels. Under this form the coherence of the ground level with every excited level decays at $1/T_\varphi$, and that between excited levels does not decay. This form changes the working-point residual from $3.20\times10^{-3}$ to $3.19\times10^{-3}$. It lowers $P_f$ from $1.6\times10^{-5}$ to $3.7\times10^{-6}$. The residual follows the computational coherence alone, and both forms give it the same $T_2$.

\subsection{Model variants and the four-model comparison}\label{sec:models}

Two waveform models are propagated end to end. The dispersive model is a three-level transmon with levels $|g\rangle,|e\rangle,|f\rangle$ and charge ladder $b=|g\rangle\langle e|+\sqrt2|e\rangle\langle f|$. The $e$--$f$ matrix element is therefore $\sqrt2$ by construction. The frame rotates at $\omega_R$ for the qubit and at $\bar\omega_r-\Omega_R$ for the cavity. In this frame the cavity is displaced by the prescribed classical amplitude $\bar\alpha(t)$, and the qubit is driven at the envelope Rabi frequency $\Omega_R(t)$. The Hamiltonian is
\begin{equation}
\begin{aligned}
H/\hbar&=\alpha|f\rangle\langle f|+\frac{\Omega_R(t)}{2}\left(b+b^\dagger\right)+\delta_{\rm sb}\,\delta a^\dagger\delta a\\
&\quad+S\left[|\bar\alpha(t)|^2+\bar\alpha(t)(\delta a+\delta a^\dagger)+\delta a^\dagger\delta a\right]\\
&\quad-\Delta_q(t)\left(|e\rangle\langle e|+2|f\rangle\langle f|\right),
\end{aligned}
\end{equation}
with $S={\rm diag}(\chi,-\chi,\chi_f)$ and $\chi_f=-2.419\chi$ from the second-order Jaynes-Cummings perturbation on the harmonic ladder, the value fixed in this three-level model. The exact-ladder dispersive model uses the exact pull of $|f\rangle$, $\chi_f=-2.63\chi$. The amplitude $\bar\alpha(t)$ is real in the simulation gauge. The Stark term uses the instantaneous tracking condition $\Delta_q(t)=-2\chi|\bar\alpha(t)|^2$. The cavity loss enters through the Lindblad dissipator $\kappa\mathcal D[\delta a]$, with $\mathcal D[L]\rho=L\rho L^\dagger-\tfrac12\{L^\dagger L,\rho\}$. The $2\Omega_R$ counter-rotating exchange pair is retained. The unconditional density matrix is propagated with fixed-step RK4 at $\Delta t=104.17\,\mathrm{ps}$ and Fock cutoff $N_{\rm ph}=7$. Converging the Fock cutoff over $N_{\rm ph}=5,7,9,11$ leaves the $P_e$ of the worse basis seed at $2.9574\times10^{-4}$ and $F_{g,0}$ at $0.999217$, with changes below $6\times10^{-14}$. Halving and quartering $\Delta t$ from $104.17\,\mathrm{ps}$ changes $P_e$ by at most $2\times10^{-11}$ and $P_f$ by $2.1\times10^{-10}$. The cavity residual changes by $2\times10^{-16}$ and $F_{g,0}$ by $2.3\times10^{-10}$.

\begin{table}[!htbp]
\caption{Optimized waveform in four models. Dispersive: the three-level dispersive model. Exact: the same dispersive model with the exact charge ladder and the exact per-level cavity pulls of the transmon in Table~\ref{tab:box}. Full-coupling: the charge-basis transmon with the full multi-level charge-cavity exchange, sum-frequency terms dropped, step $2\,\mathrm{ps}$. All terms: every term of the Hamiltonian kept, step $1\,\mathrm{ps}$. The paired column gives the excited-state populations $P_e$ of the $|g,0\rangle$ and $|e,0\rangle$ seeds in units of $10^{-4}$. The material column adds $T_1=300\,\mu\mathrm{s}$ and $T_\varphi=1\,\mathrm{ms}$. The values for the worse basis seed are given for $P_f$, for the cavity residual $n_{\rm cav}$, and for the joint ground-state fidelity $F_{g,0}=\langle g,0|\rho|g,0\rangle$ after the ringdown. All four rows propagate the same $6\,\mu\mathrm{s}$ waveform. The two-state dark-state estimate is $(G/2\Omega_R)^2=2.33\times10^{-4}$.}
\label{tab:full}
\scriptsize
\setlength{\tabcolsep}{1.5pt}
\begin{tabular}{@{}lrrrrr@{}}
\toprule
Model & $P_e$ ($g/e$) & $P_e$ (material) & $P_f$ & $n_{\rm cav}$ & $F_{g,0}$ \\
\midrule
Dispersive & $2.96/2.89$ & $2.18\times10^{-3}$ & $1.9\times10^{-6}$ & $4.9\times10^{-4}$ & $0.999217$ \\
Exact & $3.03/2.86$ & $2.19\times10^{-3}$ & $1.9\times10^{-6}$ & $4.9\times10^{-4}$ & $0.999209$ \\
Full-coupling & $4.94/4.97$ & $2.30\times10^{-3}$ & $1.9\times10^{-6}$ & $5.4\times10^{-4}$ & $0.998963$ \\
All terms & $5.67/5.66$ & $2.37\times10^{-3}$ & $9.7\times10^{-5}$ & $5.5\times10^{-4}$ & $0.998799$ \\
\bottomrule
\end{tabular}
\end{table}

The full-coupling model is the charge-basis transmon of Sec.~\ref{sec:model} with its exact energies and charge matrix elements, coupled to the cavity by the full multi-level charge-cavity exchange of Eq.~\eqref{eq:Hlab}. Let $\omega_q$ denote the dressed $g$--$e$ frequency. For the reference device $\omega_q/(2\pi)=4.9992\,\mathrm{GHz}$, which rounds to the $5\,\mathrm{GHz}$ of Table~\ref{tab:box}. Let $\omega_{\rm s}$ denote the sideband tone frequency. In the frames rotating at $\omega_q$ and $\omega_{\rm s}$, the driven Hamiltonian is obtained from
\begin{equation}
\begin{aligned}
\frac{H}{\hbar}={}&\frac{H_q}{\hbar}+\omega_{r,\rm bare}\,a^\dagger a+g\,(a+a^\dagger)\frac{\hat n}{n_{01}}\\
&+\varepsilon(t)e^{-i\omega_{\rm s} t}a+\varepsilon^*(t)e^{i\omega_{\rm s} t}a^\dagger\\
&+\Omega_x(t)\cos[\omega_qt+\psi(t)]\,\frac{\hat n}{n_{01}}\\
&+\Omega_y(t)\sin[\omega_qt+\psi(t)]\,\frac{\hat n}{n_{01}},
\end{aligned}
\end{equation}
where $\psi(t)=\int\Delta_q(t')\,dt'$ tracks the Stark shift and $\Delta_q(t)=-2\chi|\bar\alpha(t)|^2$. The sideband envelope $\varepsilon(t)$ is referred to the mean dressed cavity frequency $\bar\omega_r$. The bare cavity detunes from the tone by $\omega_{r,\rm bare}-\omega_{\rm s}$. The displaced frame therefore carries a residual linear term equal to the mean pull of the cavity, $0.71\,\mathrm{MHz}$. In this frame the full-coupling model keeps the terms rotating at the qubit-cavity detuning and drops the sum-frequency terms at $\omega_q+\omega_{\rm s}$, $2\omega_q$, and $2\omega_{\rm s}$. The all-terms model keeps every term. In the full-coupling model the thermal bath acts on the physical cavity field $a=\delta a+\bar\alpha$, with dissipators $\kappa(n_{\mathrm{th}}+1)\mathcal D[a]+\kappa n_{\mathrm{th}}\mathcal D[a^\dagger]$. The dispersive model applies the same dissipators to the fluctuation mode $\delta a$. The transmon carries relaxation at rate $1/T_1$ through the charge ladder and pure dephasing $\sqrt{2/T_\varphi}\,{\rm diag}(0,1,2,3,4)$.

Every full-coupling-model propagation and optimization uses the coupling solved for the exact cavity pull of Table~\ref{tab:box}. The closed-form value enters only the dispersive model. The bare cavity frequency is solved so that the cavity frequency dressed by the qubit in $|g\rangle$ is $7.000\,\mathrm{GHz}$, and the frames rotate at the dressed frequencies. The AC-Stark shift of the computational transition per cavity photon is $-2\chi$ in both models to within $0.5\,\mathrm{kHz}$. The sideband tone is placed $\Omega_R$ below the mean frequency $\bar\omega_r$, which is $\Omega_R+\chi$ below the cavity frequency measured with the qubit in $|g\rangle$.

Both models use the same bath convention. The physical cavity field is $a=\delta a+\bar\alpha(t)$, and the thermal bath has downward and upward rates $k_\downarrow=\kappa(n_{\mathrm{th}}+1)$ and $k_\uparrow=\kappa n_{\mathrm{th}}$. In the laboratory frame the master equation then contains $k_\downarrow\mathcal D[a]\rho+k_\uparrow\mathcal D[a^\dagger]\rho$. The displacement transformation $\rho_D=D^\dagger(\bar\alpha)\rho D(\bar\alpha)$ shifts $a$ by the c-number $\bar\alpha$. The dissipator $\mathcal D[\delta a+\bar\alpha]$ therefore expands into $\mathcal D[\delta a]$ plus linear terms in $\delta a$ and a c-number term. With the mean-field envelope of Eq.~\eqref{eq:port}, these terms combine with the drive and the derivative of $\bar\alpha$ into the residual linear drive of the displaced frame.

The full-coupling model retains the exact displaced-field dissipator, including these cross terms, and the residual mean-pull term of $0.71\,\mathrm{MHz}$. In the dispersive model the prescribed $\bar\alpha$ satisfies the mean-field equation at the reference frequency. The same bath then reduces to the fluctuation-mode form $\kappa(n_{\mathrm{th}}+1)\mathcal D[\delta a]+\kappa n_{\mathrm{th}}\mathcal D[\delta a^\dagger]$ used above. The two models therefore differ in whether the finite mean-pull detuning and the displaced-field cross terms are kept, not in the physical bath. At $n_{\mathrm{th}}=0$ the cross terms are the coherent damping already contained in Eq.~\eqref{eq:port}. At finite $n_{\mathrm{th}}$ the full-coupling model keeps the physical-field form.

The prescribed $\bar\alpha(t)$ in Eq.~\eqref{eq:port} is the target displacement at the mean dressed frequency, not the instantaneous mean field of the full-coupling model. In the full-coupling propagation the cavity field evolves under the residual mean-pull drive. The photon number $\langle a^\dagger a\rangle=|\bar\alpha(t)|^2+2\bar\alpha(t)\,\mathrm{Re}\langle\delta a\rangle+\langle\delta a^\dagger\delta a\rangle$ then oscillates between $3.5$ and $6.7$ during the pump plateau. Its time average is $4.94$ for the two basis seeds, against the prescribed target $|\bar\alpha|^2=4.84$. A static steady-state response to the mean pull alone would give $5.70$. The instantaneous realized mean amplitude is $\alpha_{\rm eff}=\langle a\rangle$. The full-coupling propagation uses the full multi-level charge-cavity exchange, with no separate $G$. The nominal slow-mode exchange inferred from the prescribed displacement is $G=1.1\kappa$. The tracked phase $\psi(t)$ follows the prescribed $\bar\alpha(t)$. Replacing the tracked plateau amplitude by the realized mean $|\alpha_{\rm eff}|^2=4.94$ changes the residual of the worse basis seed only from $4.9727\times10^{-4}$ to $4.9768\times10^{-4}$. With the static $5.70$ the residual is $4.9921\times10^{-4}$. The calibration therefore uses the measured AC-Stark shift at the mean operating displacement rather than fast feedback. All full-coupling-model residuals and robustness scans use the full propagated field.

Table~\ref{tab:full} collects the results. The full-coupling model reproduces the cooling, the drain, and the unwinding of the dispersive model. Of the gap between the dispersive and full-coupling residuals, the intermediate exact-ladder dispersive model accounts for the step from $2.96\times10^{-4}$ to $3.03\times10^{-4}$. The Purcell floor of Eq.~\eqref{eq:purcellfloor} accounts for the rest, $2.0\times10^{-4}$, a value close to it. The other differences between the two models are not separated here. In the all-terms model, with the coupling refitted to the same exact cavity pull, the sum-frequency terms raise the residual by about $14\%$. They also raise the second-excited-level population from $1.9\times10^{-6}$ to $9.7\times10^{-5}$.

Switched on one group at a time at the coupling of the full-coupling model, three groups of sum-frequency terms hardly change the result. These are the counter-rotating halves of the two drives and the part of the exchange that the classical intracavity field exerts on the qubit. Each moves $P_e$ by less than $0.3\%$ and $P_f$ by at most two percent. The rise of $P_f$ comes from the counter-rotating terms of the exchange alone, the ones that rotate at $\omega_q+\omega_{\rm s}$.

These terms dress $|e,0\rangle$ with $|f,1\rangle$ at the amplitude $g n_{ef}/(\omega_r+\omega_{ef})$, where $n_{ef}$ is the charge matrix element of the $e$--$f$ transition in units of $n_{01}$. Cavity loss turns that dressing into population at the rate $\Gamma_\uparrow=\kappa[g n_{ef}/(\omega_r+\omega_{ef})]^2=37\,\mathrm{s}^{-1}$ at the coupling of the all-terms model. With every drive off and the qubit started in $|e,0\rangle$, the all-terms model gains $|f\rangle$ population at $36\,\mathrm{s}^{-1}$ over the first $50\,\mu\mathrm{s}$. The full-coupling model gains none. A dressed state keeps half its weight in $|e\rangle$ and gains $|f\rangle$ population at half that rate. In the ideal model nothing removes it, so the $3.5\,\mu\mathrm{s}$ from the start of the pump to the end of the Rabi tone give $6.5\times10^{-5}$. The corresponding values for the two seeds are $6.9\times10^{-5}$ and $9.7\times10^{-5}$.

The terms also change the cavity pull, which is why the all-terms model solves its own coupling. Keeping the terms at the coupling of the full-coupling model lowers the exchange by three percent and leaves residuals between $1.5\times10^{-2}$ and $2.3\times10^{-2}$ for the two seeds. Dropping them at the coupling of the all-terms model leaves residuals between $1.9\times10^{-2}$ and $2.1\times10^{-2}$. At the working point the all-terms row of Table~\ref{tab:robustness}, $P_f=1.1\times10^{-4}$, is the upper bound on $P_f$ quoted in this work. The four rows of Table~\ref{tab:full} use the same waveform family and parameters, with the exact-ladder and full-coupling variants replacing only the model. The two-state dark-state estimate at the reference point is $(G/2\Omega_R)^2=2.33\times10^{-4}$. Against it, $P_e=2.96\times10^{-4}$ in the dispersive model and $3.03\times10^{-4}$ in the exact-ladder model. The full-coupling model gives $4.97\times10^{-4}$ and the all-terms model $5.67\times10^{-4}$. The convergence checks fix the numerical error of the full-coupling and all-terms models well below these differences.

The mechanism and its residual scaling survive without the dispersive and rotating-wave approximations. The bright population is pumped down, the displacement drains, and the unwinding returns the qubit to its ground state. The final residual is therefore taken from the full-coupling model.

\subsection{Recipes and unwinding}

The recipes vary the pump duration, $\bar\alpha$, the ramp times and exponents, the $\pi/2$ shape, and the DRAG quadratures. In the optimized recipe the DRAG quadrature is $\Omega_y=-\beta\dot\Omega_x/\alpha$ at $\beta=0.5$, applied to the $\sin^2$ pulse and to the Rabi ramp edges. The ramp is $[(1-\cos\pi x)/2]^p$, and the $\pi/2$ pulse has peak $33.3\,\mathrm{MHz}$. Table~\ref{tab:recipes} collects the baseline, beat-node, short-pump, flat-top, and optimized results, and Table~\ref{tab:waveform} in Appendix~\ref{app:C} lists the segments of the optimized waveform.

Table~\ref{tab:recipes} lists the parameters and final errors of the five recipes. The baseline holds a displacement $\bar\alpha=0.8$ for $7.8\,\mu\mathrm{s}$ and ends with a $20\,\mathrm{ns}$ rectangular $\pi/2$ pulse. Three intermediate recipes shorten the ramps, end the pump at a beat node, or replace the rectangular pulse by a smooth flat-top one. The optimized recipe raises $\Omega_R/(2\pi)$ to $9\,\mathrm{MHz}$ and $\bar\alpha$ to 2.2. Both envelopes then stay at the $40\,\mathrm{MHz}$ reference scale, with a sideband amplitude of $39.6\,\mathrm{MHz}$. The recipe holds the pump for $2.405\,\mu\mathrm{s}$ and steepens the edges. It adds DRAG with coefficient 0.5 to the Rabi edges and to a $15\,\mathrm{ns}$ $\sin^2$ $\pi/2$ pulse of peak $33.3\,\mathrm{MHz}$. It rings down for $2.275\,\mu\mathrm{s}$. In the full-coupling model the dispersive-optimized waveform is kept, and two parameters are re-tuned. The Rabi ramp-off becomes $0.096\,\mu\mathrm{s}$ with exponent $5$. The sideband tone moves $6\,\mathrm{kHz}$ closer to the cavity than $\Omega_R+\chi$, the placement of the dispersive description. It ends $9.119\,\mathrm{MHz}$ below the cavity frequency measured with the qubit in $|g\rangle$.

Optimization shortens the reset from $12$ to $6\,\mu\mathrm{s}$. It lowers the basis-seed residual from $2.00\times10^{-3}$ to $4.97\times10^{-4}$ and the $f$-level population to $1.9\times10^{-6}$. The intermediate recipes reach similar residuals. The beat-node recipe takes $9.83\,\mu\mathrm{s}$ and ends at $4.88\times10^{-4}$. The short-pump and flat-top recipes take $7.53\,\mu\mathrm{s}$ and end at about $4.9\times10^{-4}$ to $5.0\times10^{-4}$. The optimized recipe is therefore the shortest of the recipes tested at that residual level. The prescribed displacement puts $|\bar\alpha|^2=4.84$ photons in the cavity, $0.8\%$ of $n_{\rm crit}=601$. The nominal exchange is $G=1.1\kappa$, so the slow mode is in the beat regime. The joint ground-state population after the reset is $0.99897$ and $0.99896$ for the two basis seeds.

The coherent-control segments, that is, the edges, the ramp-off, and the $\pi/2$ pulse, last $0.36\,\mu\mathrm{s}$. They admit the pulse-shaping and shortcut tools of coherent control~\cite{motzoi2009,gueryodelin2019,an2016}. These tools can shorten or clean them but leave the two dissipative segments untouched.

\begin{table}[!htbp]
\caption{Unwinding of the optimized waveform in the full-coupling model. The order of the steps is varied; the first row is the reference sequence. The first value column gives the larger final $P_e$ of the two basis seeds, without material decoherence. The second column adds material decoherence at $T_1=300\,\mu\mathrm{s}$ and $T_\varphi=1\,\mathrm{ms}$. The nodal rows lengthen the pump by $0.40\,\mu\mathrm{s}$, to the next node of the bright population at the end of the pump, and change nothing else. The last two rows start from the dark dressed state at step $5\,\mathrm{ps}$, without material decoherence. Here $P_e$ is the excited-state population.}
\label{tab:unwind}
\footnotesize
\setlength{\tabcolsep}{3pt}
\begin{tabular}{@{}p{4.35cm}rr@{}}
\toprule
Sequence & $P_e$ (ideal) & $P_e$ (material) \\
\midrule
drain, Rabi off, $\pi/2$ & $4.97\times10^{-4}$ & $2.30\times10^{-3}$ \\
same without the $\pi/2$ pulse & $0.500$ & $0.496$ \\
Rabi off, drain, $\pi/2$ & $4.56\times10^{-2}$ & $4.74\times10^{-2}$ \\
Rabi off and drain together, $\pi/2$ & $4.38\times10^{-2}$ & $4.55\times10^{-2}$ \\
\midrule
nodal pump, then drain, Rabi off, $\pi/2$ & $1.57\times10^{-2}$ & $1.73\times10^{-2}$ \\
nodal pump, then Rabi off, drain, $\pi/2$ & $1.31\times10^{-2}$ & $1.54\times10^{-2}$ \\
\midrule
dark dressed state as input, drain, Rabi off, $\pi/2$ & $4.45\times10^{-4}$ & -- \\
dark dressed state as input, Rabi off, drain, $\pi/2$ & $1.39\times10^{-3}$ & -- \\
\bottomrule
\end{tabular}
\end{table}

Pulse shaping acts at three edges. The cavity edges carry the counterdiabatic term of Eq.~\eqref{eq:port}, Sec.~\ref{sec:box}. Without it the displacement is not followed during the ramps, and the fluctuation mode is shaken. On the qubit pulses, the DRAG quadrature of the $\pi/2$ pulse matters most. DRAG on the two Rabi edges is a smaller correction. The unwinding step alone starts from the dark dressed state and isolates the residual of the ramp-off and the $\pi/2$ pulse. The full reset residual is set by the pump and drain.

\begin{table}[!htbp]
\caption{Illustrative, model-dependent comparison of three all-microwave resets by first-crossing time in one three-level dispersive Lindblad model on the reference device. All three use the common $40\,\mathrm{MHz}$ envelope budget and run without material decoherence or thermal photons. Entries are the time in $\mu$s at which the total qubit excitation $P_{\rm exc}$ of the worst seed falls below the target while the cavity holds at most $5\times10^{-4}$ photons. A dash marks a target not reached. Seeds, drive conventions, and the remaining caveats are given in the text. The table is not an equal-condition performance comparison and does not rank the protocols.}
\label{tab:compare}
\footnotesize
\setlength{\tabcolsep}{3pt}
\begin{tabular}{@{}lllll@{}}
\toprule
$\kappa/(2\pi)$ (MHz) & Target & $\Lambda$ funnel & Two-pulse & This work \\
\midrule
$0.25$ & $0.2\%$, $0.03\%$ & $18.3$, $22.0$ & $9.8$, $10.1$ & $6.1$, $6.1$ \\
$0.5$ & $0.2\%$, $0.03\%$ & $45.0$, $61.4$ & $21.6$, $28.0$ & $3.2$, $22.5$ \\
$1.0$ & $0.2\%$, $0.03\%$ & $95.3$, $130.2$ & $45.5$, $59.3$ & $13.2$, $22.3$ \\
$2.0$ & $0.2\%$, $0.03\%$ & $193.1$, $263.9$ & $92.0$, $120.0$ & --, -- \\
\bottomrule
\end{tabular}
\end{table}

\subsection{Equal-linewidth protocol comparison and reported reset values}\label{sec:compare}

Table~\ref{tab:compare} compares the three protocols in the common three-level dispersive model at equal linewidth. At $\kappa/(2\pi)=0.25\,\mathrm{MHz}$ the optimized Rabi-driven waveform of Sec.~\ref{sec:waveform} reaches both targets in $6.1\,\mu\mathrm{s}$. The scaled-family waveform of Table~\ref{tab:kappa} has a shorter first-crossing time. Its full-coupling-model residual of $5.37\times10^{-4}$ lies above the $5\times10^{-4}$ target, so it is not used at this linewidth. Table~\ref{tab:literature} lists reported experimental values for orientation, with the definitions of time and residual stated by the cited references.

To reproduce the comparison, each protocol is propagated in the same three-level dispersive Lindblad model with the reference device and the $40\,\mathrm{MHz}$ envelope budget. The reference device has $g/(2\pi)=48.30\,\mathrm{MHz}$ and $\chi/(2\pi)=0.125\,\mathrm{MHz}$. The budget caps the peak envelope amplitude of every tone at $40\,\mathrm{MHz}$, in the convention of Sec.~\ref{sec:box}. For a resonant two-level drive this is an off-diagonal matrix element of $20\,\mathrm{MHz}$. The one exception is the $e$--$f$ $\pi$ pulse of the two-pulse reset, which is $5\,\mathrm{ns}$ long and has an off-diagonal element of $50\,\mathrm{MHz}$. The $e$--$f$ drive of the funnel stays far below the budget. The sideband drive of both competing protocols is capped through its two-photon matrix element, $g_{\rm sb}/(2\pi)=73\,\mathrm{kHz}$ at the budget.

Each protocol is scanned separately for the two targets. For every linewidth and target, the funnel is scanned over the two drive couplings around the critically damped point after $50\,\mathrm{ns}$ ramps. The two-pulse reset is scanned over the swap duration with a fixed $5\,\mathrm{ns}$ $e$--$f$ $\pi$ pulse and then refined around its optimum. Its swap takes $8.4\,\mu\mathrm{s}$ at $0.25\,\mathrm{MHz}$ and grows with the linewidth. The Rabi-driven entries are the fixed-family waveforms of Sec.~\ref{sec:linewidth}: the one with the shorter first-crossing time for $0.2\%$ and the lower-residual one for $0.03\%$. The rate ceiling $\kappa/3$ of the funnel is the analytic asymptote of its three-level cascade.

The first-crossing time is the first sample at which the total qubit excitation $P_{\rm exc}=P_e+P_f$ of the worst seed lies below the target while the cavity holds at most $5\times10^{-4}$ photons. The time is interpolated between samples when the excitation crosses the target between steps. The seeds are $|e,0\rangle$ and $|f,0\rangle$ for the funnel, $|e,0\rangle$ for the two-pulse reset, and $|g,0\rangle$ and $|e,0\rangle$ for this work. The waveform of this work may be followed by an idle ringdown. All runs keep the seed states, the target definitions, and the cavity criterion fixed. No material decoherence or thermal photons enter Table~\ref{tab:compare}. Its entries are first-crossing times computed in the common model, not values quoted from the original work. The $0.03\%$ target is evaluated only within this dispersive model, because the full-coupling residual of this protocol stays above it.

At the working point instead, no protocol reaches $0.2\%$ at any linewidth. These runs use $T_1=300\,\mu\mathrm{s}$, $T_\varphi=1\,\mathrm{ms}$, and $n_{\mathrm{th}}=10^{-3}$, with the parameters that the ideal scan selected. The funnel settles at $2.0\times10^{-3}$. The two-pulse reset, whose swap is a coherent evolution of $9$ to $124\,\mu\mathrm{s}$, ends between $1.7\times10^{-2}$ and $6.4\times10^{-2}$. This protocol ends between $2.5\times10^{-3}$ and $6.3\times10^{-3}$ in the common model.

Read together, the entries of Table~\ref{tab:literature} separate the hardware requirements. Appendix~\ref{app:D} compares them side by side with the calibration each scheme needs.

\begin{table}[!htbp]
\caption{Reported reset times and residuals of selected experiments, as quoted in the cited references, with the simulated values of this work below the rule that separates them. The definitions of the reported time and residual differ among experiments, and the table is not a model-level comparison. Table~\ref{tab:compare} compares three protocols in the same model. For Zhou et al.\ the time in parentheses includes photon depletion of the resonator. For Chen et al.\ the time includes leakage and coupler reset. The entries for this work are numerical simulations of the full-coupling-model optimized waveform started from a near-vacuum cavity. They include the $2.275\,\mu\mathrm{s}$ ringdown and exclude the cavity pre-drain. They are worst-case values over computational-subspace inputs, not experimental measurements. The lower simulated row adds material decoherence at $T_1=300\,\mu\mathrm{s}$ and $T_\varphi=1\,\mathrm{ms}$, and thermal photons at $n_{\mathrm{th}}=10^{-3}$.}
\label{tab:literature}
\footnotesize
\setlength{\tabcolsep}{2.5pt}
\begin{tabular}{@{}p{2.35cm}p{2.55cm}p{1.5cm}r@{}}
\toprule
Reference & Mechanism & Time & Residual \\
\midrule
Magnard~et~al.~\cite{magnard2018} & $\Lambda$ funnel, planar transmon & $<500$ ns & $0.2\%$ \\
Egger~et~al.~\cite{egger2018} & two pulses, fixed frequency & $210$ ns & $1.7\pm0.1\%$ \\
Geerlings~et~al.~\cite{geerlings2013} & double drive, 3D transmon & $<3\,\mu$s & $\le0.5\%$ \\
Sunada~et~al.~\cite{sunada2022} & intrinsic Purcell filter & $100$ ns & $<1.7\%$ \\
Zhou~et~al.~\cite{zhou2021} & flux-modulated transmon & \mbox{$34$ ($284$) ns} & $0.08\pm0.08\%$ \\
Chen~et~al.~\cite{chen2026} & tunable coupler & $88$ ns & $<1\%$ \\
\midrule
This work, simulation, ideal model & Rabi-dressed sideband & $6.04\,\mu$s & $0.0546\%$ \\
This work, simulation, with $T_1$, $T_\varphi$, $n_{\mathrm{th}}$ & same, whole computational subspace & $6.04\,\mu$s & $0.327\%$ \\
\bottomrule
\end{tabular}
\end{table}

\subsection{Linewidth scan}\label{sec:linewidth}

\begin{table*}[!t]
\caption{Waveforms of the linewidth scan re-tuned in the full-coupling model. The optimized row is the waveform of Table~\ref{tab:recipes}. Frequencies are in MHz and times in $\mu$s. Column definitions are given in the text. Total is the duration of the waveform as listed. In the three rows with a cavity residual above $10^{-3}$, this duration is shorter than the ringdown that a joint ground-state reset needs.}
\label{tab:kappa}
\scriptsize
\renewcommand{\arraystretch}{0.85}
\setlength{\tabcolsep}{1.1pt}
\begin{tabular}{@{}llrrrrrrrrr@{}}
\toprule
Family & $\kappa/(2\pi)$ (MHz) & $\Omega_R/(2\pi)$ (MHz) & $\bar\alpha$ & $t_{\rm pump}$ ($\mu$s) & Total ($\mu$s) & $P_e$ (dispersive) & $P_e$ (full-coupling) & $P_e$ with $T_1,T_\varphi$ & $P_e$ with $n_{\mathrm{th}}$ & Cavity residual \\
\midrule
optimized & 0.25 & 9 & 2.20 & 2.405 & 6.04 & $2.96\times10^{-4}$ & $4.97\times10^{-4}$ & $2.30\times10^{-3}$ & $1.40\times10^{-3}$ & $5.4\times10^{-4}$ \\
scaled & 0.25 & 9 & 1.13 & 2.024 & 3.52 & $2.18\times10^{-4}$ & $5.37\times10^{-4}$ & $2.83\times10^{-3}$ & $1.27\times10^{-3}$ & $1.64\times10^{-2}$ \\
fixed & 0.5 & 9 & 1.80 & 1.622 & 2.28 & $3.50\times10^{-4}$ & $7.01\times10^{-4}$ & $2.01\times10^{-3}$ & $1.55\times10^{-3}$ & $7.58\times10^{-3}$ \\
scaled & 0.5 & 12 & 0.90 & 1.654 & 2.31 & $3.10\times10^{-4}$ & $1.08\times10^{-3}$ & $2.39\times10^{-3}$ & $1.94\times10^{-3}$ & $7.2\times10^{-3}$ \\
fixed & 0.75 & 12 & 1.50 & 7.386 & 7.71 & $3.28\times10^{-4}$ & $8.88\times10^{-4}$ & $2.45\times10^{-3}$ & $1.89\times10^{-3}$ & $7.02\times10^{-5}$ \\
scaled & 1 & 18 & 0.70 & 1.421 & 1.91 & $4.19\times10^{-4}$ & $2.44\times10^{-3}$ & $3.35\times10^{-3}$ & $3.40\times10^{-3}$ & $8.7\times10^{-4}$ \\
fixed & 0.25 & 13 & 1.54 & 3.780 & 7.47 & -- & $6.00\times10^{-4}$ & $2.72\times10^{-3}$ & $1.54\times10^{-3}$ & $1.79\times10^{-4}$ \\
fixed & 0.25 & 18 & 1.11 & 2.100 & 5.79 & -- & $2.40\times10^{-3}$ & $4.84\times10^{-3}$ & $3.18\times10^{-3}$ & $6.54\times10^{-4}$ \\
\bottomrule
\end{tabular}
\end{table*}

The waveform family was reoptimized in the scaled and fixed families at the linewidths of Table~\ref{tab:kappa}, in the dispersive model and with the same $40\,\mathrm{MHz}$ drive budget for every envelope. In the scaled family the coupling grows with the linewidth so that $2\chi=\kappa$ at every point. In the fixed family the coupling, and with it $\chi/(2\pi)=0.125\,\mathrm{MHz}$, stays at the reference value, and only the linewidth grows. Every waveform keeps its displacement below $n_{\rm crit}/10$. The scan varies the Rabi frequency, the displacement, and the pump duration around the two analytic beat nodes~\eqref{eq:nodes} or, below the beat threshold $G=\kappa/4$, over four to twenty-six decay times of the slow mode. It then scans the drain time, the ringdown, and the ramp durations. Finally it refines the pump under the material and thermal channels. For each family and linewidth the scan keeps the waveform with the lowest residual and the fastest one whose residual stays below $5\times10^{-4}$.

The fastest waveform of each family and linewidth within the $40\,\mathrm{MHz}$ budget was then re-tuned in the full-coupling model. Two waveforms at the reference linewidth and larger Rabi frequency were re-tuned as well. The re-tuning starts with a scan of the pump duration at the placement of the dispersive tone. It continues with one pass of coordinate descent on the worse of the two basis seeds over the sideband frequency, the pump duration, the phase of the $\pi/2$ pulse, the two DRAG coefficients, and the exponent of the Rabi ramp-off. Every other parameter of the dispersive selection is kept.

Table~\ref{tab:kappa} lists the re-tuned waveforms, their durations, and their residuals of the two models and of the decoherence channels. In the table, $\Omega_R$ is the Rabi frequency and $\bar\alpha$ the displacement amplitude. The columns $t_{\rm pump}$ and Total give the pump duration and the full duration after re-tuning. The dispersive $P_e$ column gives the residual of the dispersive-selected waveform. The full-coupling $P_e$ column and the cavity residual column refer to the ideal full-coupling model at step $2\,\mathrm{ps}$. The columns $P_e$ with $T_1,T_\varphi$ and $P_e$ with $n_{\mathrm{th}}$ add material decoherence and $n_{\mathrm{th}}=10^{-3}$ thermal photons independently to the ideal full-coupling model. They are evaluated at step $5\,\mathrm{ps}$ for the re-tuned rows and $2\,\mathrm{ps}$ for the optimized row.

\section{Numerical methods, decoherence budget, and assertions}\label{app:C}

\subsection{Reproduction procedure}\label{sec:repro}

All results follow from five deterministic steps. First, we diagonalize $H_q$ in the charge basis at $n_g=0$, with 41 charge states and the stated $E_C$ and $E_J$. We keep five levels and extract the energies $\hbar\omega_j$ and the charge matrix elements $n_{jk}$. We then solve for the coupling so that the exact cavity pull between $|g\rangle$ and $|e\rangle$ equals $2\chi/(2\pi)=0.25\,\mathrm{MHz}$. We solve for $\omega_{r,\mathrm{bare}}$ so that the cavity frequency dressed by $|g\rangle$ is $7.000\,\mathrm{GHz}$. Second, we construct the full-coupling driven Hamiltonian of Eq.~\eqref{eq:Hdrive} in the frame rotating at $\omega_q$ and $\omega_{\rm s}$. It carries the envelope $\varepsilon(t)$ of Eq.~\eqref{eq:port} and the tracked detuning $\Delta_q(t)=-2\chi|\bar\alpha(t)|^2$. The edges, phases, and DRAG quadratures are those quoted in Sec.~\ref{sec:waveform} and Appendix~\ref{app:B}. Table~\ref{tab:waveform} collects them in one place, together with the propagation and its channels.

Third, we evolve the unconditional density matrix with
\begin{equation}
\dot\rho=-\frac{i}{\hbar}[H(t),\rho]+\sum_\mu\left(L_\mu\rho L_\mu^\dagger-\frac{1}{2}\{L_\mu^\dagger L_\mu,\rho\}\right).
\label{eq:lindblad}
\end{equation}
We start from a basis seed, a cardinal superposition, or one of the input states of Table~\ref{tab:coverage}. We add only the channels of the case being computed. Cavity loss and thermal gain act on the physical field $a=\bar\alpha+\delta a$, with jump operators $\sqrt{\kappa(n_{\mathrm{th}}+1)}\,a$ and $\sqrt{\kappa n_{\mathrm{th}}}\,a^\dagger$. In vacuum they reduce to $\sqrt{\kappa}\,\delta a$, up to the terms absorbed by the port envelope of Eq.~\eqref{eq:port}. Transmon relaxation is $L=\sqrt{1/T_1}\,B$, where $B$ is the lowering operator of the normalized exact charge ladder. The decay from level $j+1$ to $j$ therefore carries the factor $(n_{j,j+1}/n_{01})^2$. Pure dephasing is $L_\varphi=\sqrt{2/T_\varphi}\,{\rm diag}(0,1,2,3,4)$. We read $P_e$, $P_f$, $P_{\rm exc}$, the cavity residual, and $F_{g,0}$ from the final density matrix. For the basis-seed value we take the worse of the two seeds.

Fourth, we select a waveform through coordinate scans in the dispersive model at the $40\,\mathrm{MHz}$ envelope budget. The scans cover the pump duration, $\bar\alpha$, $\Omega_R$, the ramp times and exponents, the $\pi/2$ shape, and the DRAG coefficients. Coordinate descent in the full-coupling model then follows at the time step of Appendix~\ref{app:B}, over the sideband frequency, the pump duration, the $\pi/2$ phase, two DRAG coefficients, and the ramp exponents. The objective is the worse basis seed's $P_e$. A row is accepted only after the convergence tests reported there.

Fifth, we obtain the model comparison from the four Hamiltonians of Sec.~\ref{sec:models}. The protocol comparison uses the common three-level model and the first-crossing criterion of Sec.~\ref{sec:compare}. The linewidth scan uses the scaled and fixed coupling families and the re-tuning prescription of Sec.~\ref{sec:linewidth}. The worst case over the computational subspace comes from the six computational input states. The final full-coupling-model rows use $\Delta t=2\,\mathrm{ps}$. They keep five Fock states of the fluctuation mode and five transmon levels. The scans use $5\,\mathrm{ps}$ and the all-terms rows $1\,\mathrm{ps}$. No fitted parameter enters outside the quoted calibration procedure. Every table and figure is fixed by these equations and the parameter tables. The results are generated with standard Julia libraries. The independent checks of Sec.~\ref{sec:checks} use NumPy and SciPy.

\begin{table}[!htbp]
\caption{Working point of the optimized waveform and of its propagation. Times are measured from the start of the sideband turn-on. Every edge has the shape $[(1-\cos\pi x)/2]^p$ over its duration, with $x$ from 0 to 1 and $p$ the listed exponent. The Rabi turn-on and the drain have $p=1$. The DRAG quadrature of a qubit pulse is $\Omega_y=-\beta\dot\Omega_x/\alpha$. Rates and amplitudes are angular. The values quoted in MHz are the rate divided by $2\pi$. Here $B$ is the lowering operator of the normalized charge ladder.}
\label{tab:waveform}
\scriptsize
\setlength{\tabcolsep}{3pt}
\begin{tabular}{@{}ll@{}}
\toprule
Rabi frequency $\Omega_R/(2\pi)$ & $9\,\mathrm{MHz}$ \\
Sideband tone below the cavity in $|g\rangle$ & $9.119\,\mathrm{MHz}$ \\
Sideband amplitude $\varepsilon_{\rm sb}/(2\pi)$ & $39.6\,\mathrm{MHz}$ \\
Displacement $\bar\alpha$, $|\bar\alpha|^2$ & $2.2$, $4.84$ \\
Exchange $G$, $G/\kappa$ & $2\pi\times0.275\,\mathrm{MHz}$, $1.1$ \\
Tracked detuning on the plateau $\Delta_q/(2\pi)$ & $-1.21\,\mathrm{MHz}$ \\
\midrule
Sideband turn-on, exponent $p$ & $0$ to $0.150\,\mu\mathrm{s}$, $2$ \\
Rabi turn-on & $0.150$ to $0.250\,\mu\mathrm{s}$ \\
Pump plateau & $0.250$ to $2.655\,\mu\mathrm{s}$ \\
Sideband drain & $2.655$ to $3.655\,\mu\mathrm{s}$ \\
Rabi ramp-off, exponent $p$ & $3.655$ to $3.751\,\mu\mathrm{s}$, $5$ \\
$\pi/2$ pulse: length, peak & $15\,\mathrm{ns}$, $33.3\,\mathrm{MHz}$ \\
DRAG $\beta$: $\pi/2$ pulse, Rabi edges & $0.5$, $0.5$ \\
Axis of the $\pi/2$ pulse from the Rabi axis & quarter turn \\
Ringdown & $3.766$ to $6.041\,\mu\mathrm{s}$ \\
\midrule
Transmon levels, Fock states & $5$, $5$ \\
Time step: final numbers, scans & $2\,\mathrm{ps}$, $5\,\mathrm{ps}$ \\
Cavity loss & $\sqrt{\kappa(n_{\rm th}+1)}\,a$ \\
Thermal gain & $\sqrt{\kappa n_{\rm th}}\,a^\dagger$ \\
Transmon relaxation & $\sqrt{1/T_1}\,B$ \\
Pure dephasing & $\sqrt{2/T_\varphi}\,{\rm diag}(0,1,2,3,4)$ \\
\bottomrule
\end{tabular}
\end{table}

\subsection{Decoherence budget}\label{sec:budget}

\begin{table*}[!htbp]
\caption{Decoherence budget of the optimized waveform in the full-coupling model, for the worse of the two basis seeds. The table lists the excited-state population $P_e$, the second-excited-level population $P_f$, the cavity residual $n_{\rm cav}$, and the joint ground-state fidelity $F_{g,0}=\langle g,0|\rho|g,0\rangle$ after the ringdown. The material, thermal, and working-point rows add the decoherence channels stated in the row to the ideal model. The all-terms row uses the all-terms model at the working point. The ideal reference value is $4.97\times10^{-4}$. All entries come from numerical simulations, with no experimental validation.}
\label{tab:robustness}
\footnotesize\renewcommand{\arraystretch}{0.92}
\setlength{\tabcolsep}{4pt}
\begin{tabular}{@{}lrrrr@{}}
\toprule
Condition & Worst $P_e$ & $P_f$ & $n_{\rm cav}$ & $F_{g,0}$ \\
\midrule
ideal & $4.97\times10^{-4}$ & $1.9\times10^{-6}$ & $5.4\times10^{-4}$ & $0.998963$ \\
$T_1=300\,\mu\mathrm{s}$, $T_\varphi=1\,\mathrm{ms}$ & $2.30\times10^{-3}$ & $1.4\times10^{-5}$ & $5.5\times10^{-4}$ & $0.997141$ \\
$n_{\mathrm{th}}=10^{-3}$ & $1.40\times10^{-3}$ & $3.9\times10^{-6}$ & $1.54\times10^{-3}$ & $0.997063$ \\
$T_1=300\,\mu\mathrm{s}$, $T_\varphi=1\,\mathrm{ms}$, $n_{\mathrm{th}}=10^{-3}$ & $3.20\times10^{-3}$ & $1.6\times10^{-5}$ & $1.5\times10^{-3}$ & $0.995254$ \\
all terms, working point & $3.27\times10^{-3}$ & $1.1\times10^{-4}$ & $1.6\times10^{-3}$ & $0.995091$ \\
\bottomrule
\end{tabular}
\end{table*}

The increments of Table~\ref{tab:robustness} are nearly additive. Material decoherence adds $1.80\times10^{-3}$ to the ideal value and thermal photons $0.90\times10^{-3}$. Together they add $2.70\times10^{-3}$, giving the working-point value of $3.20\times10^{-3}$. The all-terms row uses the all-terms model at a time step of $1\,\mathrm{ps}$. It leaves the working-point residual nearly unchanged and raises $P_f$ by a factor of about 7.

\subsection{Input states and the worst case over the computational subspace}\label{sec:coverage}

\begin{table}[!htbp]
\scriptsize
\caption{Input states left by an imperfect pre-drain, each propagated with the optimized waveform in the full-coupling model over $6\,\mu\mathrm{s}$ with a step of $5\,\mathrm{ps}$. States that start with photons use seven Fock states. Each coherent row gives the worst of four phases of the field relative to the sideband tone. Here $P_e$ is the excited-state population, $P_f$ the second-excited-level population, and $F_{g,0}$ the joint ground-state fidelity after the ringdown.}
\label{tab:coverage}
\setlength{\tabcolsep}{1pt}
\begin{tabular}{@{}lrrrr@{}}
\toprule
Input & $P_e$ & $P_f$ & Cavity residual & $F_{g,0}$ \\
\midrule
$|g,0\rangle$ & $4.94\times10^{-4}$ & $1.7\times10^{-6}$ & $5.3\times10^{-4}$ & $0.998972$ \\
$|e,0\rangle$ & $4.97\times10^{-4}$ & $1.8\times10^{-6}$ & $5.4\times10^{-4}$ & $0.998963$ \\
\midrule
coherent, $|\beta|^2=0.01$ & $1.05\times10^{-3}$ & $1.9\times10^{-6}$ & $5.8\times10^{-4}$ & $0.998412$ \\
coherent, $|\beta|^2=0.05$ & $3.23\times10^{-3}$ & $2.1\times10^{-6}$ & $6.3\times10^{-4}$ & $0.996238$ \\
coherent, $|\beta|^2=0.1$ & $5.94\times10^{-3}$ & $2.2\times10^{-6}$ & $6.7\times10^{-4}$ & $0.993526$ \\
coherent, $|\beta|^2=0.3$ & $1.70\times10^{-2}$ & $2.7\times10^{-6}$ & $7.7\times10^{-4}$ & $0.982658$ \\
\midrule
thermal, $\bar n=0.01$ & $1.01\times10^{-3}$ & $1.7\times10^{-6}$ & $5.3\times10^{-4}$ & $0.998460$ \\
thermal, $\bar n=0.1$ & $5.45\times10^{-3}$ & $1.8\times10^{-6}$ & $5.3\times10^{-4}$ & $0.994011$ \\
\midrule
$|g,1\rangle$ & $5.19\times10^{-2}$ & $2.2\times10^{-6}$ & $5.4\times10^{-4}$ & $0.947570$ \\
$|e,1\rangle$ & $5.31\times10^{-2}$ & $6.0\times10^{-4}$ & $5.4\times10^{-4}$ & $0.945745$ \\
$|g,2\rangle$ & $8.47\times10^{-2}$ & $2.7\times10^{-6}$ & $6.4\times10^{-4}$ & $0.914681$ \\
\midrule
$|f,0\rangle$ & $3.52\times10^{-3}$ & $9.9\times10^{-1}$ & $6.3\times10^{-4}$ & $0.003675$ \\
$(|g,1\rangle+|e,0\rangle)/\sqrt2$ & $2.67\times10^{-2}$ & $1.8\times10^{-6}$ & $7.5\times10^{-4}$ & $0.972581$ \\
$(|g,0\rangle+|e,1\rangle)/\sqrt2$ & $2.71\times10^{-2}$ & $3.1\times10^{-4}$ & $3.2\times10^{-4}$ & $0.972260$ \\
\bottomrule
\end{tabular}
\end{table}

So far the reset stage assumes an ideal pre-drain. Table~\ref{tab:coverage} lists what an imperfect one costs in the full-coupling model. A residual coherent cavity field of mean occupation $n_0$ raises $P_e$ from $4.97\times10^{-4}$ to $0.97$--$1.05\times10^{-3}$ at $n_0=0.01$. At $0.1$ and $0.3$ the values are $5.1$--$5.9\times10^{-3}$ and $1.3$--$1.7\times10^{-2}$. Each range covers four phases of the field relative to the sideband tone. A thermal cavity state gives $1.0\times10^{-3}$ at $n_0=0.01$ and $5.5\times10^{-3}$ at $0.1$. A single initial cavity photon gives $5.2\times10^{-2}$. The growth is linear, about $0.05$ per initial photon, and nearly independent of the field phase.

Qubit-cavity entangled inputs such as $(|g,1\rangle+|e,0\rangle)/\sqrt2$ leave $2.7\times10^{-2}$, a value set by their cavity photon. An initial $|f,0\rangle$ is not pumped by the sideband tone. It stays in $|f\rangle$ with probability $0.993$ and leaves $P_e=3.5\times10^{-3}$. The cavity must therefore be drained to about $0.01$ photons for the stage to stay near $10^{-3}$. A passive pre-drain reaches that from ten photons in $4.4\,\mu\mathrm{s}$ at the reference linewidth. The estimated latency from the end of readout is then about $10.5\,\mu\mathrm{s}$, of which $6\,\mu\mathrm{s}$ is the reset stage. An active cavity reset shortens the first part. This $10.5\,\mu\mathrm{s}$ figure is a passive pre-drain estimate plus the reset stage, not a joint simulation of readout, pre-drain, and reset. It excludes leakage removal. Such a joint propagation remains for future work.

Each quantity reported in this paper is linear in the input density matrix. For inputs in the computational subspace, $\rho=\sum_{ij}\rho_{ij}|i\rangle\langle j|$ with $|i\rangle=|g,0\rangle$ or $|e,0\rangle$, a quantity $X$ therefore reads $X(\rho)=\mathrm{Tr}[Q_X\rho]$. Here $Q_X$ is a $2\times2$ Hermitian matrix. Its diagonal comes from the two basis seeds, its real off-diagonal part from $|\pm x\rangle$, and its imaginary part from $|\pm y\rangle$. So six propagations determine $X$ for every input state. The extreme eigenvalues of $Q_X$ are the worst cases over the subspace, for pure and mixed inputs alike. Table~\ref{tab:subspace} lists the six input states at the ideal point. For each decoherence condition it gives the basis-seed value next to the worst case over the subspace.

\begin{table*}[!t]
\caption{The six computational input states and the worst case over the computational subspace, both in the full-coupling model. (a) The input states at the ideal point and step $2\,\mathrm{ps}$: excited-state population $P_e$, second-excited-level population $P_f$, total qubit excitation $P_{\rm exc}=1-\langle g|\rho_q|g\rangle$, cavity residual, and joint ground-state fidelity $F_{g,0}$ after the ringdown. (b) Worst case over the computational subspace at step $2\,\mathrm{ps}$. For $P_e$ the table gives the worse of the two basis seeds and the largest eigenvalue over all computational-subspace inputs. For the total qubit excitation $P_{\rm exc}$ and the cavity residual it gives the largest eigenvalue over the same inputs. For the joint ground-state fidelity $F_{g,0}$ it gives the smallest eigenvalue. Material decoherence means $T_1=300\,\mu\mathrm{s}$ and $T_\varphi=1\,\mathrm{ms}$. The all-terms rows use the all-terms model at step $1\,\mathrm{ps}$. All entries are numerical simulations with no experimental validation.}
\label{tab:subspace}
\scriptsize
\setlength{\tabcolsep}{4pt}
\begin{tabular}{@{}lrrrrr@{}}
\toprule
\multicolumn{6}{@{}l}{(a) Input states at the ideal point} \\
Input & $P_e$ & $P_f$ & $P_{\rm exc}$ & Cavity residual & $F_{g,0}$ \\
\midrule
$|g,0\rangle$ & $4.94\times10^{-4}$ & $1.9\times10^{-6}$ & $4.96\times10^{-4}$ & $5.3\times10^{-4}$ & $0.998972$ \\
$|e,0\rangle$ & $4.97\times10^{-4}$ & $1.9\times10^{-6}$ & $4.99\times10^{-4}$ & $5.4\times10^{-4}$ & $0.998963$ \\
$|+x\rangle$ & $5.46\times10^{-4}$ & $1.9\times10^{-6}$ & $5.48\times10^{-4}$ & $1.1\times10^{-3}$ & $0.998385$ \\
$|-x\rangle$ & $4.45\times10^{-4}$ & $1.9\times10^{-6}$ & $4.47\times10^{-4}$ & $3.6\times10^{-6}$ & $0.999549$ \\
$|+y\rangle$ & $4.96\times10^{-4}$ & $1.9\times10^{-6}$ & $4.98\times10^{-4}$ & $5.4\times10^{-4}$ & $0.998965$ \\
$|-y\rangle$ & $4.95\times10^{-4}$ & $1.9\times10^{-6}$ & $4.97\times10^{-4}$ & $5.3\times10^{-4}$ & $0.998969$ \\
\midrule
\multicolumn{6}{@{}l}{(b) Basis seeds and whole computational subspace} \\
& Basis seeds & \multicolumn{4}{c}{Whole computational subspace} \\
\cmidrule(lr){2-2}\cmidrule(lr){3-6}
Condition & $P_e$ & $P_e$ & $P_{\rm exc}$ & Cavity residual & $F_{g,0}$ \\
\midrule
ideal & $4.97\times10^{-4}$ & $5.46\times10^{-4}$ & $5.48\times10^{-4}$ & $1.1\times10^{-3}$ & $0.998385$ \\
material decoherence & $2.30\times10^{-3}$ & $2.40\times10^{-3}$ & $2.41\times10^{-3}$ & $1.1\times10^{-3}$ & $0.996518$ \\
$n_{\mathrm{th}}=10^{-3}$ & $1.40\times10^{-3}$ & $1.43\times10^{-3}$ & $1.43\times10^{-3}$ & $2.1\times10^{-3}$ & $0.996508$ \\
material decoherence, $n_{\mathrm{th}}=10^{-3}$ & $3.20\times10^{-3}$ & $3.27\times10^{-3}$ & $3.29\times10^{-3}$ & $2.1\times10^{-3}$ & $0.994654$ \\
\midrule
all terms, ideal & $5.67\times10^{-4}$ & $6.17\times10^{-4}$ & $7.01\times10^{-4}$ & $1.1\times10^{-3}$ & $0.998236$ \\
all terms, material decoherence, $n_{\mathrm{th}}=10^{-3}$ & $3.27\times10^{-3}$ & $3.34\times10^{-3}$ & $3.44\times10^{-3}$ & $2.1\times10^{-3}$ & $0.994505$ \\
\bottomrule
\end{tabular}
\end{table*}

\begin{figure}[!t]
\includegraphics[width=\columnwidth]{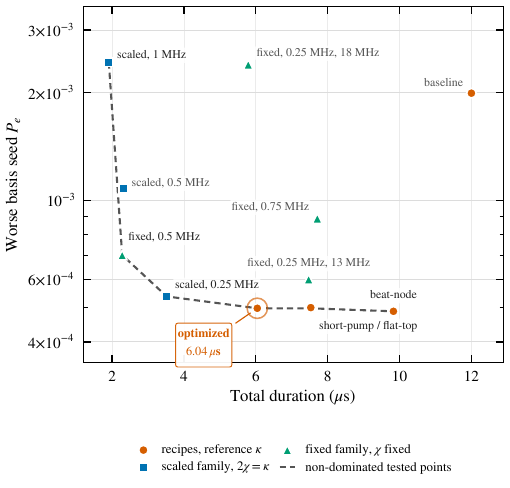}
\caption{Design guide for the Rabi-driven reset: total duration and $P_e$ of the worse basis seed for the waveforms tested in the full-coupling model. These are the five recipes of Table~\ref{tab:recipes} at the reference linewidth and the re-tuned waveforms of Table~\ref{tab:kappa}. Each point is labeled by its family, its cavity linewidth $\kappa/(2\pi)$, and its Rabi frequency $\Omega_R/(2\pi)$ where that differs from $9\,\mathrm{MHz}$. In the scaled family the coupling grows with the linewidth so that $2\chi=\kappa$. In the fixed family it stays at the reference value. The dashed line joins the tested waveforms that are not dominated in both duration and residual. All points are numerical simulations.}
\label{fig:guides}
\end{figure}

The optimized waveform was selected on the worse basis seed. Selecting it instead for the smallest eigenvalue of the fidelity matrix changes only the ringdown, which removes the cavity term. At the ideal point that eigenvalue rises from $0.998385$ to $0.998946$ with a ringdown of $2.75\,\mu\mathrm{s}$, and to $0.999222$ with $3.25\,\mu\mathrm{s}$. The total duration grows from $6.0$ to $6.5$ and $7.0\,\mu\mathrm{s}$. At the working point it rises from $0.994654$ to $0.995219$ and $0.995499$. In both cases $P_e$ is unchanged, at $5.46\times10^{-4}$ and $3.3\times10^{-3}$. A longer sideband drain is not an option. It raises the worst $P_e$ of these states to $4.0\times10^{-3}$, $1.25\times10^{-2}$, and $3.3\times10^{-2}$ for a drain of $1.25$, $1.5$, and $2.0\,\mu\mathrm{s}$ instead of $1.0\,\mu\mathrm{s}$.

\subsection{Checks}\label{sec:checks}

The charge basis keeps the 41 Cooper-pair number states $n=-20,\ldots,20$. With 21 states the five levels and the charge matrix elements agree with that reference to within $8\times10^{-11}$ and $3\times10^{-9}$. With 25 states they agree to within $3\times10^{-14}$. Evaluated at the matched coupling, the second-order sum of Eq.~\eqref{eq:pull} gives $2\chi/(2\pi)=243\,\mathrm{kHz}$, against the exact $250\,\mathrm{kHz}$. The $e$--$f$ virtual transition alone contributes $4.7$ times the net pull. The two transitions that involve the levels above $|f\rangle$ change it by $0.43\%$.

An independent NumPy implementation of the same charge-basis diagonalization and one-excitation Jaynes--Cummings spectrum reproduces the device box of Table~\ref{tab:box}. It shares no code with the Julia chain. The coupling, the bare cavity frequency, the doublet gap and its excess, the critical photon number, the Purcell lifetime, and the mixing parameter agree with the reference values to within $3\times10^{-6}$ relative, the limit set by their rounding.

\begin{table*}[!t]
\caption{Worst case over the whole computational subspace for the optimized waveform at the ideal point and the working point, compiled from Table~\ref{tab:subspace}. The working-point row adds material and thermal decoherence. All entries are numerical simulations with no experimental validation.}
\label{tab:realism}
\small
\setlength{\tabcolsep}{4pt}
\begin{tabular}{@{}lrrrl@{}}
\toprule
Level & $P_e$ & Cavity residual & $F_{g,0}$ & What the level adds \\
\midrule
ideal, noise-free & $5.46\times10^{-4}$ & $1.1\times10^{-3}$ & $0.998385$ & reference waveform \\
working point & $3.27\times10^{-3}$ & $2.1\times10^{-3}$ & $0.994654$ & material and thermal decoherence \\
\bottomrule
\end{tabular}
\end{table*}
A further independent SciPy implementation integrates the three-level dispersive Lindblad model with an adaptive eighth-order Runge--Kutta method and shares no code with the fixed-step propagators. It gives the ideal dispersive residual $P_e=2.957406\times10^{-4}$ from $|g,0\rangle$ and $2.887171\times10^{-4}$ from $|e,0\rangle$. These agree with the reference values $2.95741\times10^{-4}$ and $2.88717\times10^{-4}$ to relative differences of $1.3\times10^{-6}$ and $3.1\times10^{-7}$, the limit set by their rounding. Tightening the tolerance and halving the maximum step changes $P_e$ by less than $3\times10^{-11}$.

We tested the Purcell reading of the plateau of Fig.~\ref{fig:robustness} in a two-level Jaynes--Cummings device. There the coupling was solved for the same exact cavity pull at the detunings $0.30$, $0.45$, $0.60$, and $1.20\,\mathrm{GHz}$. The dispersive description is then the same for all four, and only $\Gamma_P=\kappa(g/\Delta)^2$ changes, with $(g/\Delta)^2$ running from $4.17\times10^{-4}$ to $1.04\times10^{-4}$. The test uses the reference waveform without DRAG and starts from $|-,0\rangle$ at $\Omega_R/(2\pi)=24\,\mathrm{MHz}$. The full-coupling model truncated to two levels gives $P_e=2.51$, $1.78$, $1.43$, and $0.88\times10^{-4}$. The two-level dispersive model gives $0.36\times10^{-4}$. The excess is $2.15$, $1.42$, $1.07$, and $0.52\times10^{-4}$. In order of decreasing $(g/\Delta)^2$, the excess is $0.52$, $0.51$, $0.51$, and $0.51$ times $(g/\Delta)^2$, against the $1/2$ of Eq.~\eqref{eq:purcellfloor}. At $18\,\mathrm{MHz}$ the coefficients are $0.50$, $0.50$, $0.50$, and $0.48$. A $2\,\mathrm{ps}$ step reproduces the $5\,\mathrm{ps}$ values. The transmon of Table~\ref{tab:box} gives coefficients $0.60$ at $24\,\mathrm{MHz}$ and $0.54$ at $18\,\mathrm{MHz}$ with five levels. With three levels it gives $0.61$ and $0.55$. The small excess over $1/2$ is the remainder of the non-dispersive corrections.

The design-box calculation gives the closed-form dispersive shift $\chi/(2\pi)=0.125\,\mathrm{MHz}$, the critical photon number $n_{\rm crit}=428.7$, the Purcell lifetime $1.092\,\mathrm{ms}$, and the doublet gap $2.0012\,\mathrm{GHz}$. The exact diagonalization of the one-excitation manifold, with the coupling solved for the exact pull, gives the gap $2.0008\,\mathrm{GHz}$, an excess of $0.831\,\mathrm{MHz}$ over $2.000\,\mathrm{GHz}$. The diagonalization confirms the doublet selection rule, with matrix elements below $10^{-15}$. The upper member of the doublet keeps $\cos\theta_0=0.9998$ of the bare $|e,0\rangle$ amplitude at the full-coupling coupling and $0.99971$ at the closed-form one. Here $\theta_0$ is the Jaynes--Cummings mixing angle, defined by $\tan2\theta_0=2g/\Delta_0$.

The single-tone dressed-doublet population is $0.9994$ after $2\,\mathrm{ms}$ at the $40\,\mathrm{MHz}$ reference amplitude. At the $\kappa/2$ ceiling a population decays to $0.2\%$ in $7.91\,\mu\mathrm{s}$. The dressed-basis identities hold to $2.2\times10^{-16}$. The static cancellation holds to machine precision. The rotating-wave secular residuals and the dark-state norm hold to $6.5\times10^{-15}$ and $3.3\times10^{-17}$, respectively. At $G=0.3\kappa$ the decay envelope attains the $\kappa/2$ ceiling.

The selection rule weakens with the offset charge but stays negligible. Away from the sweet spot $n_g=0$ the diagonal charge matrix elements are nonzero, $\langle j|\hat n|j\rangle\simeq-0.83\,n_g\,n_{01}$ for every retained level, and the doublet is no longer closed. At $n_g=0.1$, a tenth of the charge period, the matrix element of the charge drive between $|\tilde e,0\rangle$ and $|\tilde g,1\rangle$ is $8\times10^{-9}$ of $n_{01}$, and that of $(a+a^\dagger)$ is $10^{-10}$. The qubit frequency moves by about $20\,\mathrm{Hz}$ and the anharmonicity by $0.8\,\mathrm{kHz}$. The second-order cavity pull changes by less than $1\,\mathrm{Hz}$. All of these are negligible.

\section{Hardware and calibration comparison}\label{app:D}

Table~\ref{tab:hardware} compares the hardware overhead, the calibration, and the end-to-end time of the fixed-frequency all-microwave reset schemes discussed in Sec.~\ref{sec:boundary}. The model-level comparison is Table~\ref{tab:compare}. Avoiding a calibrated $e$--$f$ pulse does not make the present protocol calibration-free. The protocol replaces that pulse with the items in the last two columns of the table. The sideband frequency, the pump duration, and the $\pi/2$ phase are the most demanding, Sec.~\ref{sec:rules}. How often they must be renewed depends on the drift of the control chain, which the model does not include. The end-to-end time of this work counts the reset stage and a passive pre-drain from ten photons to $0.01$. The pre-drain takes about $4.4\,\mu\mathrm{s}$ at $\kappa/(2\pi)=0.25\,\mathrm{MHz}$. An active cavity reset shortens the pre-drain. Leakage removal is extra where it is needed.

\begin{table}[!t]
\caption{Hardware overhead, calibration, and end-to-end time of all-microwave reset schemes for fixed-frequency transmon qubits. The entries summarize the cited references and the present protocol. The model-level comparison is Table~\ref{tab:compare}.}
\label{tab:hardware}
\scriptsize
\setlength{\tabcolsep}{2pt}
\begin{tabular}{@{}p{1.0cm}p{1.75cm}p{1.0cm}p{2.25cm}p{1.6cm}@{}}
\toprule
Scheme & Hardware overhead & $e$--$f$ calibrated pulse & What has to be calibrated & End-to-end time \\
\midrule
$\Lambda$ funnel~\cite{magnard2018} & Dedicated wide-bandwidth reset resonator & Yes & $e$--$f$ drive and sideband tone & Under $500$ ns \\
Two-pulse~\cite{egger2018} & Existing readout resonator & Yes & $e$--$f$ $\pi$ pulse and swap duration & $210$ ns to $1.7\%$, before an eight-lifetime ringdown \\
Double-drive~\cite{geerlings2013} & 3D readout cavity & No & Two drive amplitudes and frequencies & Under $3\,\mu$s \\
Tunable coupler~\cite{chen2026} & Qubits with tunable couplers & No & Coupler flux pulses & $88$ ns \\
This work & Existing XY and readout lines & No & Rabi rate and amplitude, sideband frequency and amplitude, port envelope, tracked Stark detuning, pump duration, and $\pi/2$ phase & About $10.5\,\mu$s: $4.4\,\mu$s passive pre-drain and the $6\,\mu$s reset stage, plus leakage removal where needed \\
\bottomrule
\end{tabular}
\end{table}
The six-step calibration of Sec.~\ref{sec:rules} proceeds as follows. First, measure the cavity frequency with the qubit in $|g\rangle$ and the dispersive shift $\chi$. Both come from the readout frequencies of the two computational states. Second, calibrate the qubit Rabi frequency $\Omega_R$. The sideband tone then sits $\Omega_R+\chi$ below the measured $|g\rangle$ cavity frequency, with a small full-coupling offset listed in Appendix~\ref{app:B}. The measured frequency already includes the doublet-gap excess of Table~\ref{tab:box}, so the tone is referenced to it, not to the nominal detuning. Third, calibrate the realized mean intracavity photon number $|\alpha_{\rm eff}|^2$ from the AC-Stark shift of the qubit transition versus sideband amplitude. Then set the Rabi-tone detuning to $-2\chi|\alpha_{\rm eff}|^2$ for the chosen displacement. The realized mean lies close to the prescribed target $|\bar\alpha|^2=4.84$. Verify that the resonant dip moves linearly with the sideband amplitude squared. Tracking the mean realized amplitude of the plateau changes the residual negligibly, Appendix~\ref{app:B}.

Fourth, choose the sideband frequency that minimizes the residual after the unwinding sequence. The minimum is narrow, so the tone must be placed on the device. Fifth, choose the pump duration at a residual minimum monitored the same way. Sixth, measure the $f$-level population with a three-level readout or leakage randomized benchmarking and check that it is back at its pre-reset level. If it is not, lower $\Omega_R$ or use a smooth flat-top $\pi/2$ pulse.

Four constraints govern the use of the protocol in a processor. First, phase coherence. The $\pi/2$ pulse must be locked to the Rabi tone on the XY control. A phase error $\delta\phi$ adds $\sin^2(\delta\phi/2)$ to $P_e$. The lock therefore has to hold tightly enough that this term stays negligible. The Rabi tone and the $\pi/2$ pulse come from one XY source, so what must be monitored is the phase drift of that chain. Maintaining the lock across cryostat thermal cycles is a major practical burden for a hardware demonstration. Doublet-gap spectroscopy and the Stark compensation can be rechecked more slowly.

Second, the XY line is occupied. The Rabi and $\pi/2$ pulses hold the XY control from the Rabi turn-on through the $\pi/2$ pulse. For a surface-code cycle of order $1\,\mu\mathrm{s}$, this blocks parallel single-qubit gates on a shared line or on that qubit for several gate layers. Resets must therefore be scheduled into readout windows or assigned separate XY lines.

Third, sideband crosstalk. A sideband tone on a shared readout line off-resonantly drives neighboring qubits and cavities. The cross-excitation depends on frequency allocation, line isolation, and envelope shaping. The single-qubit model does not include it. Reset and readout must share the readout port in time-separated windows.

Fourth, the filter passband. Any Purcell or readout filter must pass the sideband frequency as well as the readout band. The sideband frequency lies one Rabi frequency below the cavity.

For an experimental implementation, the waveform of Table~\ref{tab:waveform} translates into concrete hardware requirements. An arbitrary-waveform generator must have analog bandwidth sufficient for the $15\,\mathrm{ns}$ $\pi/2$ pulse and the $0.1\,\mu\mathrm{s}$ Rabi edges. The XY chain needs calibrated amplitude and phase. Both lines need a characterized complex transfer function. The power budget must be traceable to the $40\,\mathrm{MHz}$ envelope reference scale.

\section{Effective rate theory, bounds, and scaling laws}\label{app:E}

The two-state slow block of Eq.~\eqref{eq:Hslow} gives closed-form estimates that organize the numerical results and define the operating window. For exchange $G$ and linewidth $\kappa$, the slow population decays at the rate
\begin{equation}
\begin{aligned}
\gamma(G)&=\frac{\kappa}{2}-\sqrt{\frac{\kappa^2}{4}-4G^2}, && G\le \kappa/4,\\
\gamma(G)&=\frac{\kappa}{2}, && G\ge\kappa/4.
\end{aligned}
\label{eq:gammacool}
\end{equation}
To leading order in the resolved-sideband parameters $x=\kappa/\Omega_R$, $y=G/\Omega_R$, and $z=\Omega_R/|\alpha|$, and for a pump long compared with $\gamma^{-1}$, the steady bright population in the saturated regime $G\ge\kappa/4$ is
\begin{equation}
\begin{aligned}
P_e^{\rm est}&=\frac14 y^2+p_P+p_M+c_{\rm th}n_{\rm th},\\
p_P&=\frac12\Big(\frac{g}{\Delta}\Big)^2,\qquad p_M=\frac{1}{\kappa T_2},
\end{aligned}
\label{eq:residualest}
\end{equation}
with the thermal coefficient $c_{\rm th}=0.90$, the slope of the linear thermal response for $n_{\rm th}\le10^{-2}$. The first term is the counter-rotating admixture of the dark state. The second is the Purcell heating of the unfiltered port, balanced against the $\kappa/2$ pump ceiling. The third is the material heating $\Gamma_\varphi/2+\Gamma_1/4=1/(2T_2)$, balanced against the same ceiling. The fourth is the linear thermal response of the dressed steady state. The reference operating point has $x=0.028$, $y=0.031$, and $z=0.037$. The formula is an asymptotic estimate, not a full-model identity. Its relative accuracy improves as the floors dominate.

The estimate is compared with the ideal, material-decoherence, thermal-photon, and working-point rows of Table~\ref{tab:robustness}. At the reference point the terms are $y^2/4=2.33\times10^{-4}$, $p_P=2.08\times10^{-4}$, $p_M=1.70\times10^{-3}$, and $c_{\rm th}n_{\rm th}=0.90\times10^{-3}$. At the ideal point Eq.~\eqref{eq:residualest} gives $4.41\times10^{-4}$ against $4.97\times10^{-4}$, a deviation of $-11\%$. With material decoherence it gives $2.14\times10^{-3}$ against $2.30\times10^{-3}$, a deviation of $-7\%$. At $n_{\rm th}=10^{-3}$ it gives $1.34\times10^{-3}$ against $1.40\times10^{-3}$, a deviation of $-4\%$. At the working point it gives $3.04\times10^{-3}$ against $3.20\times10^{-3}$, a deviation of $-5\%$. The missing positive part is the finite-time and finite-edge cost of the waveform. Its relative weight shrinks as the floors grow. The same terms locate three crossovers. The dark-state admixture equals the Purcell floor at $y=2\sqrt{p_P}=0.0288$, close to the reference $y=0.031$. Material decoherence equals the Purcell floor at $\kappa/(2\pi)=1/(2\pi T_2 p_P)=2.04\,\mathrm{MHz}$. Thermal photons equal the Purcell floor at $n_{\rm th}=p_P/c_{\rm th}=2.3\times10^{-4}$. On the reference device the material and thermal terms dominate. At larger $\kappa$ or smaller $n_{\rm th}$ the ideal floors take over.

The envelope budget sets a closed-form slow-model lower estimate for the total duration. With $\varepsilon_{\rm sb}=2\Omega_R|\bar\alpha|\le\epsilon_{\max}$ the exchange is bounded by $G\le\chi\epsilon_{\max}/(2\Omega_R)$. Requiring the dark-state floor to leave room below the target, $(G/2\Omega_R)^2\le P_{\rm tgt}-p_P$, fixes
\begin{equation}
\Omega_R\ge\Omega_{\min}=\sqrt{\frac{\chi\epsilon_{\max}}{4\sqrt{P_{\rm tgt}-p_P}}}.
\label{eq:omegamin}
\end{equation}
For $G\ge\kappa/4$ the first bright-amplitude zero of Eq.~\eqref{eq:nodes} is $t_1(G)=[\pi/2+\arctan(\kappa/4\Omega_s)]/\Omega_s$ with $\Omega_s=\sqrt{G^2-\kappa^2/16}$. The sudden-switching schedule of Eq.~\eqref{eq:tbound} then gives
\begin{equation}
T_{\rm lb}=\min_{\Omega_R\ge\Omega_{\min}}\Big[\frac{1}{\kappa}\ln\frac{1}{2n_{\rm cav}}+\frac{t_1(G)}{2}+T_{\rm unw}\Big].
\label{eq:Tlb}
\end{equation}
At $P_{\rm tgt}=5\times10^{-4}$, $n_{\rm cav}=5.4\times10^{-4}$, and $T_{\rm unw}=0.1\,\mu\mathrm{s}$, the estimate gives $5.21$, $4.95$, and $4.78\,\mu\mathrm{s}$ for budgets of $20$, $40$, and $80\,\mathrm{MHz}$. The optimized full-coupling waveform takes $6.04\,\mu\mathrm{s}$. The drain term $\kappa^{-1}\ln(1/2n_{\rm cav})=4.35\,\mu\mathrm{s}$ dominates the bound. It sets the large-budget limit of $4.45\,\mu\mathrm{s}$. Raising the budget only shortens the coherent transfer part $t_1/2$, so the return on a larger drive budget saturates quickly. For the budgets shown, the gap of $0.8$ to $1.3\,\mu\mathrm{s}$ between the estimate and the full waveform matches the sudden-switching comparison of Sec.~\ref{sec:waveform}. The bound of Eq.~\eqref{eq:Tlb} is a lower estimate within the two-state slow model and does not include bandwidth limits. It is not a variational bound of the full system.

\bibliography{refs}

\end{document}